\documentclass[%
 10pt,
 reprint,
 amsmath,amssymb,
 aps,nofootinbib,
 superscriptaddress,
]{revtex4-1}
\usepackage{amsmath,amssymb,mathtools}
\usepackage[pdftex]{graphicx}
\usepackage{xspace}
\usepackage[pdftex]{hyperref}
\usepackage[utf8]{inputenc}
\usepackage{siunitx,physics}
\usepackage{bm}
\usepackage{float}
\usepackage{subcaption}
\usepackage{booktabs}
\usepackage{xcolor}
\usepackage[normalem]{ulem} %
\usepackage{amsmath}
\usepackage{cancel}
\usepackage{orcidlink}
\newcommand{\GeV}{\textrm{GeV}}
\newcommand{\TeV}{\textrm{TeV}}
\newcommand{\invfb}{\textrm{fb}^{-1}}
\newcommand{\rad}{\textrm{rad}}
\newcommand{\PZ}{\textrm{Z}\,}

\newcommand{\tauh}{$\tau_{\mathrm{h}}$\,}
\newcommand{\PH}{$\mathrm{H}^{0}$\,}
\newcommand{\PZprime}{\ensuremath{Z'}\xspace}

\newcommand{\pvis}{p_{\text{vis}}}          %
\newcommand{\pinv}{p_{\text{inv}}}          %
\newcommand{\ptmiss}{\vec{p}_{T}^{\,\text{miss}}}
\newcommand{\ptmissX}{\vec{p}_{T}^{\,X,\text{miss}}}   %
\newcommand{\pmissX}{\vec{p}^{\,X,\text{miss}}}        %
\newcommand{\mrecX}{m_{\text{rec}}^{X}}                %
\newcommand{\etmiss}{E_{T}^{\text{miss}}}
\newcommand{\mtautau}{m_{\tau\tau}}
\newcommand{\BLthree}{\ensuremath{(B-L)_{\rm 3G}}}  %
\newcommand{\mvis}{m_{\text{vis}}}
\newcommand{\dR}{\Delta R}
\newcommand{\Prob}{\mathcal{P}}

\begin{document}

\preprint{APS/123-QED}

\title{Ditau Mass Reconstruction for TeV-Scale Resonances at the HL-LHC: Kinematic, Likelihood-Based and Machine-Learning Methods}

\author{A. Fl\'orez \orcidlink{0000-0002-3222-0249}}%
\email{ca.florez@uniandes.edu.co}
\affiliation{Departamento de F\'isica, Universidad de Los Andes, Cra. 1 \# 18a-12, Bogot\'a, Colombia}
\author{J. Jones-P\'erez \orcidlink{0000-0002-2037-6369}}%
\email{jones.j@pucp.edu.pe}
\affiliation{Secci\'on F\'isica, Departamento de Ciencias, Pontificia Universidad Cat\'olica del Per\'u, Apartado 1761, Lima, Per\'u}
\author{A. Parra \orcidlink{0000-0003-3505-4263}}%
\email{a.parrao@uniandes.edu.co}
\affiliation{Departamento de F\'isica, Universidad de Los Andes, Cra. 1 \# 18a-12, Bogot\'a, Colombia}
\author{J. Reyes \orcidlink{0009-0008-1737-6369}}%
\email{j.reyesv@uniandes.edu.co}
\affiliation{Departamento de F\'isica, Universidad de Los Andes, Cra. 1 \# 18a-12, Bogot\'a, Colombia}
\author{C. Rodriguez \orcidlink{0000-0001-5166-2176}}%
\email{c.rodriguez45@uniandes.edu.co}
\affiliation{Departamento de F\'isica, Universidad de Los Andes, Cra. 1 \# 18a-12, Bogot\'a, Colombia}

\date{\today}%

\begin{abstract}
 Searches for new physics involving tau lepton pairs have been widely studied at colliders.  The reconstructed mass of the tau pair has been used as the main observable to search for signal over the SM background. Nevertheless, the mass of the target particle decaying to a  $\tau^{+}\tau^{-}$ pair cannot be fully reconstructed, since the 
 neutrinos from the $\tau$ decays escape detection, leaving the kinematics underconstrained. We compare the performance of four methods for ditau mass reconstruction: the reconstructed mass (reco mass), the collinear approximation, the Missing Mass Calculator (MMC), and an optimized deep neural network (DNN), using three different benchmark models: the SSM, the $B-L$ model, and a $B-L$ model restricted to the third generation, \BLthree. The reco mass and the DNN extend the exclusion reach at \SI{137}{\invfb} by {300--800 \GeV} and the discovery reach at \SI{3000}{\invfb} by 500--1000 {\GeV} (for the SSM and \BLthree\ models) with respect to the collinear approximation and the MMC. For a hypothetical excess of the \BLthree { \PZprime} at $\SI{2.5}{\TeV}$ at the HL-LHC, the ditau channel alone measures the mass within $-7\%/+12\%$ and the coupling within $-18\%/+39\%$. The precision is limited by the statistics of the simulated background at high mass.
\end{abstract}

\maketitle

\section{\label{sec:intro}Introduction}

Various experimental and theoretical studies, including high-precision measurements, have been conducted on the resonant production of Standard Model (SM) particles, such as the electroweak \PZ boson or the Higgs \PH boson.
Building on these studies, searches for new particles with (pseudo)scalar and vector nature have been widely explored~\cite{2024-ATLAS-top-philic,a-searches-ATLAS, scalar-bottom-cms,DM-tau-cms,3gen-leptoquarks-ATLAS}. These searches include light and heavy neutral Higgs states ($\phi$, $A$) expected from models with extra Higgs doublets, \PZprime bosons predicted by models with additional gauge symmetries, and a pseudoscalar state $``\mathrm{a}"$ proposed in models with extended Higgs sectors~\cite{a-searches-ATLAS,ATLAS2018DitauHeavy,Ferber:2023DarkHiggs}.

The lack of evidence for physics beyond the SM has motivated the exploration of models with non-universal couplings, with special interest in scenarios where new particle states have larger decay rates to third-generation fermions~\cite{EFT-3gen,2024-ATLAS-top-philic,3gen-leptoquarks-ATLAS,nonuniversal-zprime,exclusion-limits-BSM}. 

Indeed, experimental bounds on such scenarios are significantly less stringent~\cite{LHC-constraints_WZprime}. This is mainly due to experimental challenges: the larger masses of third-generation particles allow for both leptonic and hadronic decays, enriching their phenomenology while complicating their detection~\cite{articlereplication,Elagin:2010aw,NN2}. In particular, their short lifetimes and the neutrinos present in both their hadronic and leptonic decay modes pose additional challenges, making these objects more difficult to reconstruct and identify than those of the first two generations.

The $\tau$ lepton, with a mass of $m_{\tau}\simeq\SI{1.777}{\GeV}$, is the heaviest of all leptons, and decays before reaching any active detector element~\cite{Rodriguez-Sanchez:2025nsm, DAmante2025ThirdGeneration, CMS2022DeepTau}. Thus, its short lifetime prevents it from being reconstructed as a stable particle in the detector, with only its decay products being detectable~\cite{DAmante2025ThirdGeneration, CMS2022DeepTau}. 
This lepton disintegrates via the weak interaction in two main modes, decaying leptonically approximately \SI{35}{\percent} of the time, as $\tau\to\ell\,\nu_{\ell}\,\nu_{\tau}$ with $\ell = e, \, \mu$ and $\nu_{\ell} \, , \nu_{\tau}$ the corresponding (anti)neutrinos, while the remaining \SI{65}{\percent} corresponding to hadronic decays, $\tau\to\text{hadrons}\,+\nu_{\tau}$~\cite{Rodriguez-Sanchez:2025nsm}.

The hadronic mode is characterised by a $\nu_{\tau}$ accompanied by one or three charged tracks, known as one- or three-prong decays, respectively, with five-prong decays also occurring at a much smaller rate~\cite{Hayrapetyan2025DeepTauV25, CMS2022DeepTau}. When two $\tau$ leptons are considered together, these branching fractions give three possible topologies for the $\tau^{+}\tau^{-}$ system: fully leptonic (\SI{12}{\percent}); semileptonic (\SI{46}{\percent}); and fully hadronic (\SI{42}{\percent})~\cite{Rodriguez-Sanchez:2025nsm}. 

In phenomenological and experimental studies aiming to probe the resonant production of new particles decaying to tau lepton pairs ($\tau^{+}\tau^{-}$), under various theoretical motivations, the reconstructed mass of the ditau system has been proposed as the main observable for maximizing the sensitivity to a signal above the SM background prediction. Different strategies, including the visible mass~\cite{Elagin:2010aw} and reconstructed mass~\cite{CMS:2024nmz} methods, the collinear approximation~\cite{Ellis:1987xu,Matyszkiewicz2025TauPair}, the SVfit algorithm~\cite{svfit}, the Missing Mass Calculator (MMC)~\cite{Elagin:2010aw}, and methods based on machine learning~\cite{articlereplication,NN2}, have been proposed as optimal tools to explore the phase space where a signal might be found, depending on the benchmark model used. 

The aforementioned approaches rely on different assumptions and have specific conditions of applicability, differing mainly in how they account for the invisible energy and momentum carried away by the neutrinos. For example, the visible- and reconstructed-mass observables rely only on measured quantities and are defined for every event. In contrast, the collinear approximation, the MMC and regression-based methods aim to reconstruct the full invariant mass, but require additional assumptions, decay-kinematics information, or training samples. Consequently, we consider that their performance cannot be assessed solely by how closely the reconstructed mass peak matches the nominal resonance mass. The shape of the reconstructed signal distribution relative to the background distribution, particularly on the tails, can also play an important role in determining the sensitivity of a high-mass search.

In this article, we compare the performance of four methods for ditau mass reconstruction in the fully hadronic channel, denoted by \tauh\tauh. We focus on the reconstructed mass method (reco mass), the collinear approximation, the MMC, and an optimized deep neural network (DNN).\footnote{The SVfit algorithm, whose performance has been extensively documented by CMS~\cite{svfit}, is not included in this comparison due to its computational demands and reliance on an event-by-event missing transverse momentum covariance matrix, which requires detailed detector reconstruction. In addition, since both SVfit and the MMC use likelihood-based approaches to account for the unobserved neutrino kinematics, the MMC is chosen as  representative of this class of methods, allowing the comparison to focus on approaches that differ in how they account for the invisible momentum.}
The comparison is performed using three benchmark models involving a \PZprime gauge boson: the sequential standard model (SSM), the $B-L$ model and the \BLthree\ model, with $B-L$ charges restricted to the third generation. The latter is particularly interesting because the \PZprime boson couples to leptons only through the third generation, making $\tau\tau$ its leading leptonic signature.

Our study addresses several aspects that have not been fully explored in other comparisons. For example, previous studies using DNN have shown improvements in reconstruction performance compared to other methods ~\cite{articlereplication,NN2}. However, they primarily focus on the reconstruction itself, rather than evaluating its impact on discovery sensitivity and parameter measurements across different high-mass benchmark models. A sharper mass peak does not guarantee a better sensitivity, which depends on the statistical separation between signal and background. This separation is reduced if a method loses signal events or extends the background to high masses. Moreover, we improve the implementation of the DNN and MMC algorithms and evaluate their performance across the different benchmark models. For example, for the DNN, we use signal samples that retain the finite width of the resonance, allowing the network to learn from a realistic signal kinematic distribution. Furthermore, we pay particular attention to the treatment of the resonance line shape, which is essential for ensuring a consistent comparison of the reconstruction methods, especially in the context of DNN-based reconstruction. In particular, we simulate the full line shape of the resonance, including its tail towards low masses. Other studies may keep only the events close to the nominal mass, a choice that is not always reported. We find that this choice changes the conclusions on the relative performance of the reconstruction methods, so it should be specified when comparing results.
For the MMC algorithm, we improve its implementation by extending the parameterization of the probability density functions to cover $\tau$ lepton transverse momenta up to approximately 2~{\TeV}, and relax the mass-shell constraint for candidates with visible masses above the $\tau$ mass.

The discovery and exclusion reach of the different ditau mass reconstruction algorithms is evaluated taking the \SI{137}{\invfb} of integrated luminosity in Run 2 of the Large Hadron Collider (LHC), and the expected \SI{3000}{\invfb} for the High-Luminosity LHC (HL-LHC). Furthermore, we investigate the precision with which the mass and coupling of a hypothetical \PZprime can be determined in the presence of a signal excess. Together with the improvements to the MMC and DNN algorithms, this setup allows us to perform a more comprehensive and reliable assessment of the reconstruction techniques in the high-mass regime.  

This article is organized as follows.  Section \ref{sec:kinematics} presents important aspects of the kinematics of ditau systems relevant to the four mass reconstruction techniques under study. Section \ref{sec:methods}, focuses on the physical and mathematical aspects of each algorithm, while the details of the three \PZprime benchmark models used in the study are presented in Section \ref{sec:implementation}. Finally, the results and their discussion are presented in Sections \ref{sec:results} and \ref{sec:discussion}, respectively.

\section{Kinematics of the ditau system}\label{sec:kinematics}

Consider a heavy mediator $X$ (e.g. a $H$ or $A$, or \PZprime boson) produced at a hadron collider and decaying to a $\tau^{+}\tau^{-}$ pair. Since each $\tau$ decays before reaching any active detector element, its four-momentum is split into a visible part, carried by the reconstructed charged decay products, and an invisible part, carried by the neutrinos, which are not directly detectable~\cite{DAmante2025ThirdGeneration, Seeba2026ParticleTransformerTau},
\begin{equation}\label{eq:ptau}
    p_{\tau}^{(i)} = \pvis^{(i)} + \pinv^{(i)}~, %
\end{equation}
where $i=1,2$ correspond to each of the $\tau^\pm$ being pair-produced.
The spatial part of each is parameterized by its transverse momentum $p_{T}$, pseudorapidity $\eta$ and azimuthal angle $\phi$, with $p_{z}=p_{T}\sinh\eta$ and $|\vec{p}\,|=p_{T}\cosh\eta$. The energy and three-momentum of each system define its invariant mass, $(m_{\text{vis}}^{(i)})^{2}=(\pvis^{(i)})^{2}$ and $(m_{\text{inv}}^{(i)})^{2}=(\pinv^{(i)})^{2}$, so that
\begin{equation}\label{eq:energies}
    E_{\text{vis}}^{(i)}=\sqrt{|\vec{p}_{\text{vis}}^{\,(i)}|^{2}+(m_{\text{vis}}^{(i)})^{2}}~,
    \;
    E_{\text{inv}}^{(i)}=\sqrt{|\vec{p}_{\text{inv}}^{\,(i)}|^{2}+(m_{\text{inv}}^{(i)})^{2}} ~.
\end{equation}
Of course, when $p_{\rm inv}^{(i)}$ corresponds to a single neutrino, then $m_{\text{inv}}^{(i)}=0$. However, if there exists more than one neutrino this is no longer the case. For example, for two neutrinos  we have $\left(m_{\rm inv}^{(i)}\right)^2 = 2(p_{\nu_1} \cdot p_{\nu_2}) \neq 0$.

The mediator four-momentum is given by the sum of the two $\tau$ four-momenta, which, according to Eq.~\eqref{eq:ptau}, is equivalent to the sum of the four-momenta of all final-state particles~\cite{Seeba2026ParticleTransformerTau, CMS2025DeepMET},
\begin{equation}\label{eq:pX}
    p_{X} = p_{\tau}^{(1)} + p_{\tau}^{(2)} = \pvis^{(1)} + \pvis^{(2)} + \pinv ~,
\end{equation}
where
\begin{equation}\label{eq:pinv}
    \pinv = \pinv^{(1)} + \pinv^{(2)}
\end{equation}
is the total four-momentum carried by the invisible neutrinos~\cite{DAmante2025ThirdGeneration, Seeba2026ParticleTransformerTau}. The quantity of interest is the invariant mass of the mediator,\footnote{Recall that, due to the width $\Gamma$ of the resonance, the true $m_{\tau\tau}$ of a given event will not necessarily coincide with the theoretical $m_X$.}
\begin{equation}\label{eq:mtautau}
    \mtautau^{2} = p_{X}^{2}
    = \left(\pvis^{(1)} + \pvis^{(2)} + \pinv\right)^{2} ~.
\end{equation}
Written out in terms of energies and three-momenta, Eq.~\eqref{eq:mtautau} becomes
\begin{equation}\label{eq:mgeneral}
    \mtautau = \sqrt{
        \left(E_{\text{vis}}^{(1)}+E_{\text{vis}}^{(2)}+E_{\text{inv}}\right)^{2}
        - \left|\vec{p}_{\text{vis}}^{\,(1)}+\vec{p}_{\text{vis}}^{\,(2)}+\vec{p}_{\text{inv}}\right|^{2}
    }~,
\end{equation}
where $E_{\text{inv}}$ and $\vec{p}_{\text{inv}}$ are the energy and three-momentum of the combined invisible system defined in Eq.~\eqref{eq:pinv}.

Since $\pinv$ cannot be directly measured, reconstructing the heavy mediator mass requires determining the invisible four-momentum. This can be achieved by reconstructing or modelling $\pinv$  ~\cite{Kalinowski2025Efficient, Elagin:2010aw}, as will be discussed in Section~\ref{sec:methods}. Although different methods may adopt different prescriptions for the invisible energy $E_{\text{inv}}$ and momentum $\vec{p}_{\text{inv}}$, the expression in Eq.~\eqref{eq:mgeneral} remains unchanged~\cite{Kalinowski2025Efficient,Hubisz2010BoostedMissingEnergy}. This equation provides a common framework for mediator mass reconstruction, with each method differing in its prescription for the invisible four-momentum used in Eq. ~\eqref{eq:mgeneral}. 

Before discussing the reconstruction methods within this common framework, let us first introduce the constraints underlying their formulation and application. First, notice that 
the total width of the $\tau$ is negligible compared with $m_{\tau}$, so each $\tau$ is produced on shell and satisfies $m_{\tau}^{2}=(p_{\tau}^{(i)})^{2}=(\pvis^{(i)}+\pinv^{(i)})^{2}$. Expanding the square with Eq.~\eqref{eq:energies} gives a constraint for each value of $i$~\cite{Kalinowski2025Efficient, Elagin:2010aw}:
\begin{equation}
    \begin{aligned}
    m_{\tau}^{2} &= (m_{\text{vis}}^{(i)})^2 + (m_{\text{inv}}^{(i)})^2 + 2\left( E_{\text{vis}}^{(i)}\,E_{\text{inv}}^{(i)} - \vec{p}_{\text{vis}}^{\,(i)}\cdot\vec{p}_{\text{inv}}^{\,(i)} \right) \\
    &= (m_{\text{vis}}^{(i)})^2 + (m_{\text{inv}}^{(i)})^2 + 2\Big[ E_{\text{vis}}^{(i)}\,E_{\text{inv}}^{(i)} \\
    &\quad - p_{T,\text{vis}}^{(i)}\,p_{T,\text{inv}}^{(i)}\left(\cos\Delta\phi_{\text{vis, inv}}^{(i)} + \sinh \eta_{\text{vis}}^{(i)} \sinh \eta_{\text{inv}}^{(i)}\right) \Big]~,
    \end{aligned}
    \label{eq:mass}
\end{equation}

The second constraint is provided by transverse momentum conservation, according to which the missing transverse momentum is defined as:
\begin{equation}\label{eq:met}
    \ptmiss \;\equiv\; -\!\!\sum_{i\in\text{vis}} \vec{p}_{T,i}
    \;\approx\; \vec{p}_{T,\text{inv}}^{\,(1)} + \vec{p}_{T,\text{inv}}^{\,(2)} ~,
\end{equation}
where the sum is over all visible objects, not necessarily associated to the $\tau$ decays. The two components of $\ptmiss$ are the only direct measurements of the invisible sector~\cite{Kalinowski2025Efficient, Balunas2023METReco}, so in principle we have:
\begin{align}
    p_{T,x}^{\text{miss}} &= p_{T,\text{inv}}^{(1)}\cos\phi_{\text{inv}}^{(1)} + p_{T,\text{inv}}^{(2)}\cos\phi_{\text{inv}}^{(2)}~, \label{eq:metx}\\
    p_{T,y}^{\text{miss}} &= p_{T,\text{inv}}^{(1)}\sin\phi_{\text{inv}}^{(1)} + p_{T,\text{inv}}^{(2)}\sin\phi_{\text{inv}}^{(2)}~. \label{eq:mety}
\end{align}
As is well known, the magnitude of this vector is usually defined as the missing transverse energy $\etmiss=|\ptmiss|$.

It is worth noting that, in an ideal detector, $\ptmiss$ would be entirely determined by the transverse momenta of the invisible particles. However, the measured $\ptmiss$ is also affected by finite detector resolution and imperfect reconstruction of the visible objects \cite{CMS2025DeepMET}, which introduce additional uncertainty in the inferred transverse momenta of the invisible particles. A further limitation, particular to the decay of a heavy resonance, arises 
when the mediator is produced with negligible transverse recoil, so the two $\tau$s emerge back-to-back in the transverse plane~\cite{Elagin:2010aw}. Since each neutrino is emitted approximately collinear with its parent $\tau$, the two invisible transverse momenta point in nearly opposite directions and partially cancel in the vector sum indicated in Eq.\eqref{eq:met}~\cite{Elagin:2010aw, Camagni2026TransformerCMS, Katz2010DitauJetTagging}. The resulting $\etmiss$ is then much smaller than the scalar sum of the neutrino transverse momenta, so it constrains the invisible sector only weakly and amplifies the relative uncertainty~\cite{Elagin:2010aw, Kalinowski2025Efficient, Katz2010DitauJetTagging}.

Since the visible four-momenta $\pvis^{(i)}$ are measured in the detector, the unknowns are the four components of each invisible four-momentum $\pinv^{(i)}$: $p_{T,\text{inv}}^{(i)}$, $\eta_{\text{inv}}^{(i)}$, $\phi_{\text{inv}}^{(i)}$ and $m_{\text{inv}}^{(i)}$,  giving a total of eight unknowns. Furthermore, combining the experimental constraints from Eqs.~\eqref{eq:metx} and~\eqref{eq:mety} with the theoretical relations from Eq.~\eqref{eq:mass} yields four restrictions that apply to all $\tau$ decay channels. 

This situation can be further constrained depending on the $\tau$ decay channel. For hadronic decays, the invisible system in that branch corresponds to a single neutrino, so $m_{\text{inv}}^{(i)}=0$, removing one of the four unknowns within $p_{\rm inv}^{(i)}$. Thus, the $\tau_h\,\tau_h$ topology with two neutrinos is left with $6-4=2$ unknown degrees of freedom. For leptonic decays, since we have two neutrinos in the branch, the invisible mass is $m_{\rm inv}^{(i)} = \sqrt{2(p_{\nu_1} \cdot p_{\nu_2})} \neq 0$, and cannot be removed. This means that the fully hadronic $\tau_h\,\tau_h$ has the least number of unconstrained variables, while the fully leptonic $\tau_\ell\,\tau_\ell$ has the most. The situation is summarized for the three decay topologies in Table~\ref{tab:constraints}, in every case the system is underconstrained.

\begin{table}[tb]
\centering
\begin{tabular}{cccc}
\toprule
\textbf{Channel} & \textbf{Neutrinos} & \textbf{Unknowns} & \textbf{Constraints} \\
\midrule
$\tau_h\,\tau_h$ & $2$ & $6$ & $4$ \\
$\tau_h\,\tau_\ell$ & $3$ & $7$ & $4$ \\
$\tau_\ell\,\tau_\ell$ & $4$ & $8$ & $4$ \\
\bottomrule
\end{tabular}
\caption{Number of unknown invisible-momentum degrees of freedom and available kinematic constraints in the three $\tau^{+}\tau^{-}$ decay topologies. Further details are provided in the text.}
\label{tab:constraints}
\end{table}

It is important to emphasize that the unknown degrees of freedom are not the result of detector limitations but are intrinsically unconstrained by the kinematics of the $\tau$ decay channels. Consequently, improving the detector resolution cannot recover this missing information. Any reconstruction method must therefore introduce additional constraints or assumptions to determine the unmeasured degrees of freedom, with different methods relying on different levels of prior knowledge about the $\tau$-decay dynamics.

\section{Reconstruction Methods}\label{sec:methods}

As discussed above, different reconstruction strategies can be formulated depending on the assumptions adopted for the invisible four-momentum. The simplest approaches are the visible mass method (Section~\ref{sec:visible}), which sets $\pinv=0$, and the reco mass method (Section~\ref{sec:recomass}), which retains only the transverse components of the invisible momentum provided by $\ptmiss$~\cite{Kalinowski2025Efficient, CMS2025DeepMET, Balunas2023METReco}. More sophisticated approaches include the collinear approximation (Section~\ref{sec:collinear}), which assumes that the neutrino momenta are aligned with those of their parent $\tau$, and the MMC (Section~\ref{sec:mmc}), which assigns a probability density to each kinematically allowed configuration based on the $\tau$ decay kinematics~\cite{Elagin:2010aw, Kalinowski2025Efficient}. Finally, regression-based DNNs (Section~\ref{sec:dnn}) take a different approach, replacing explicit kinematic assumptions with a mapping learned directly from simulated events using labelled training samples~\cite{Seeba2026ParticleTransformerTau, Camagni2026TransformerCMS}. 

\subsection{Visible mass}\label{sec:visible}

The visible mass method discards the invisible sector, that is, it sets $E_{\text{inv}}=0$ and $\vec{p}_{\text{inv}}=0$. Then, the visible mass $m_{\rm vis}$ is defined with Eq.~\eqref{eq:mgeneral}, corresponding to the invariant mass of the two reconstructed $\tau_{h}$ candidates~\cite{Seeba2026ParticleTransformerTau},
\begin{equation}\label{eq:mvis}
    \mvis \equiv \sqrt{
        \left(E_{\text{vis}}^{(1)}+E_{\text{vis}}^{(2)}\right)^{2}
        - \left|\vec{p}_{\text{vis}}^{\,(1)}+\vec{p}_{\text{vis}}^{\,(2)}\right|^{2}
    }.
\end{equation}

Since the neutrino four-momenta are dropped from Eq.~\eqref{eq:mtautau}, the visible mass underestimates the true mass for every event~\cite{Elagin:2010aw, Seeba2026ParticleTransformerTau}. The magnitude of this shift is not constant: it depends on the fraction of the $\tau$ momentum carried off by the neutrino, which is determined by the decay dynamics and varies over a broad range. Consequently, the visible mass is both shifted towards lower values and smeared beyond  the spread expected from detector resolution alone. This broadening is intrinsic to the estimator and cannot be mitigated by improving the detector performance~\cite{Elagin:2010aw, Seeba2026ParticleTransformerTau, ATLAS2015TauReco}.

Despite these limitations, $\mvis$ has two properties relevant for its use as a baseline. First, it is defined for every event, so no events are lost due to its reconstruction ~\cite{Elagin:2010aw, Gallinaro2026MuonColliderTau}. Second, it relies exclusively on the two reconstructed $\tau_{h}$ candidates and thus avoids the pileup and underlying-event contamination that affects $\ptmiss$~\cite{CMS2025DeepMET, Balunas2023METReco, ATLAS2024MET}. However, the downward shift is of the same order as the mass differences one seeks to resolve, so that resonances with distinct masses produce largely overlapping $\mvis$ distributions~\cite{Elagin:2010aw, Katz2010DitauJetTagging}. 

The visible mass method shall not be studied in detail in this work, but is presented for theoretical comparison with the next four methods.

\subsection{Collinear approximation}\label{sec:collinear}

 The collinear approximation was originally proposed in~\cite{Ellis:1987xu} for the reconstruction of a Higgs boson produced in association with an energetic jet. It has since been used at both the Tevatron and the LHC~\cite{atlas_tdr,cms_tdr}. The method relies on two assumptions. First, the neutrinos from each $\tau$ decay are assumed to be collinear with the corresponding visible decay products, $\theta_{\text{inv}}^{(i)}=\theta_{\text{vis}}^{(i)}$ and $\phi_{\text{inv}}^{(i)}=\phi_{\text{vis}}^{(i)}$~\cite{Elagin:2010aw}. This is exact in the limit of infinite $\tau$ boost, and holds approximately for $p_{\tau}\gg m_{\tau}$~\cite{Elagin:2010aw, Aasvold2010MassReconstruction}. Second, the missing transverse momentum is assumed to originate exclusively from these neutrinos,  $\ptmiss=\vec{p}_{T,\text{inv}}^{\,(1)}+\vec{p}_{T,\text{inv}}^{\,(2)}$~\cite{Elagin:2010aw}.

The first assumption removes four of the six unknowns of Table~\ref{tab:constraints}, leaving only the two invisible momentum magnitudes $|\vec{p}_{\text{inv}}^{\,(i)}|$, which are then determined by the two components of Eqs.~\eqref{eq:metx}--\eqref{eq:mety}~\cite{Elagin:2010aw, Kalinowski2025Efficient}, as enabled by the second assumption. Note that the $\tau$ mass-shell conditions of Eq.~\eqref{eq:mass} do not provide additional constraints: they are automatically satisfied to the accuracy of the collinear limit ~\cite{Elagin:2010aw}. 

Solving the resulting linear $2\times2$ system gives the individual invisible momenta as
\begin{equation}\label{eq:collinear}
    |\vec p_{\text{inv}}^{\,(i)}| = (-1)^{i+1}\,\frac{\sin\theta_{\text{vis}}^{(j)}}{D}
    \left( p_{T,x}^{\text{miss}} \sin\phi_{\text{vis}}^{(j)} - p_{T,y}^{\text{miss}} \cos\phi_{\text{vis}}^{(j)} \right),
\end{equation}
for $i,j\in\{1,2\}$ with $j\neq i$, where $D$ is the determinant of the system~\cite{Elagin:2010aw},
\begin{equation}\label{eq:collinear_det}
    D = \sin\theta_{\text{vis}}^{(1)}\sin\theta_{\text{vis}}^{(2)}
        \sin\!\left(\phi_{\text{vis}}^{(2)}-\phi_{\text{vis}}^{(1)}\right),
\end{equation}
 In terms of the momentum fractions carried by the visible decay products, $x_{i} = |\vec p_{\text{vis}}^{\,(i)}|/(|\vec p_{\text{vis}}^{\,(i)}| + |\vec p_{\text{inv}}^{\,(i)}|)$ and neglecting $m_{\tau}$ and $m_{\rm vis}^{(i)}$, the invariant mass in Eq.~(\ref{eq:mgeneral}) is simplified to the collinear mass, defined as:
\begin{equation}\label{eq:mcoll}
    m_{\text{coll}} \equiv \frac{\mvis}{\sqrt{x_{1}x_{2}}}~,
\end{equation}
with $\mvis$ given by Eq.~\eqref{eq:mvis}~\cite{Kalinowski2025Efficient}. 

The method has two drawbacks, both of which occur when the two visible systems are back-to-back in the transverse plane, as expected for a resonance produced with small transverse momentum. The first is a \emph{degeneracy}: the determinant of Eq.~\eqref{eq:collinear_det} vanishes when $\phi_{\text{vis}}^{(1)}=\phi_{\text{vis}}^{(2)}\pm\pi$~\cite{Elagin:2010aw}, as Eqs.~(\ref{eq:metx}) and~(\ref{eq:mety}) cannot be solved for $p_{T,\rm inv}^{(1)}$ and $p_{T,\rm inv}^{(2)}$, leading $\vec p_{\rm inv}^{\,(i)}$ to diverge. The momentum fractions $x_i$ are then driven to zero, so Eq.~\eqref{eq:mcoll} overestimates the mass~\cite{Elagin:2010aw}.

This situation produces a tail towards high masses in the collinear-mass distribution, affecting the expected signal significance. In addition, whenever $D\to0$ any uncertainty in the $\ptmiss$ measurement is amplified by $1/|D|$. It is therefore applicable only to events in which the ditau system is boosted, typically by recoiling against an energetic jet, so that the visible decay products are not back-to-back.

The second drawback is the \emph{loss of events}. The solutions of Eq.~\eqref{eq:collinear} are physical only if both invisible momenta are positive, $|\vec p_{\text{inv}}^{\,(i)}|>0$, or equivalently if $0<x_{i}<1$~\cite{Elagin:2010aw}. Geometrically, writing $\ptmiss$ as a linear combination of the two visible transverse directions, this requires the missing-momentum vector to lie inside the angular wedge spanned by $\vec{p}_{T,\text{vis}}^{\,(1)}$ and $\vec{p}_{T,\text{vis}}^{\,(2)}$, as shown in Eq.~(\ref{eq:met}).
In the back-to-back limit this wedge closes up, that is, $\ptmiss\to\vec0$, such that the latter becomes very sensitive to small mismeasurements. In this case, the measured $p_{T,x}^{\rm miss}$ and $p_{T,y}^{\rm miss}$ will not be related to neutrinos, and the reconstructed $|\vec p_{\rm inv}^{\,(i)}|$ could turn out negative. This would leave the event with no physical solution, and would have to be removed from the analysis. The reconstruction efficiency is therefore below unity, decreasing for resonances produced with little transverse recoil~\cite{Elagin:2010aw}.

\subsection{Reco mass }\label{sec:recomass}

The reco mass method, rather than assuming a direction for each neutrino, makes partial use of the invisible sector by treating the measured transverse component as if it were the entire invisible four-momentum. In other words, the prescription is to promote $\ptmiss$ into a three-momentum with vanishing longitudinal component and to assign it zero invariant mass~\cite{Balunas2023METReco, CMS2025DeepMET, CMSMET2019},
\begin{equation}\label{eq:metprescription}
    \vec{p}_{\text{inv}}  \equiv \left(p_{T,x}^{\text{miss}},\,p_{T,y}^{\text{miss}},\,0\right),
    \qquad
    E_{\text{inv}} = \etmiss ,
\end{equation}
Substituting this assumption into Eq.~\eqref{eq:mgeneral} gives the reconstructed mass of the $\tau^{+}\tau^{-}$ system,
\begin{equation}\label{eq:mT_full}
m_{\text{rec}}^2 =\left(E^{(1)}_{\text{vis}}+E^{(2)}_{\text{vis}}+\etmiss\right)^{2}- \left|\vec{p}_{\text{vis}}^{\,(1)}+\vec{p}_{\text{vis}}^{\,(2)}+\ptmiss\right|^{2} .
\end{equation}
This reduces to the visible mass of Eq.~\eqref{eq:mvis} when $\etmiss\to 0$ and, like $\mvis$, it is defined for every event.

The limitation of Eq.~\eqref{eq:mT_full} lies in the object from which it is constructed. Being the negative vector sum of all reconstructed objects in the event, $\ptmiss$ absorbs the mismeasurement of every jet, the underlying event, and the pileup~\cite{CMS2025DeepMET, CMSMET2019}. In its search for $Z'\to\tau\tau$, the CMS Collaboration therefore replaced it with an estimator built solely from the two reconstructed $\tau$ candidates, coming from the mediator $X$~\cite{CMS:2024nmz},
\begin{equation}\label{eq:altmet}
    \ptmissX \equiv
    -\left(\vec{p}_{T,\text{vis}}^{\,(1)}+\vec{p}_{T,\text{vis}}^{\,(2)}\right),
\end{equation}
which by construction does not depend on those contributions. Since transverse momentum conservation in the event reads $\vec{p}_{T}^{\,X}=\vec{p}_{T,\text{vis}}^{\,(1)}+\vec{p}_{T,\text{vis}}^{\,(2)}+\vec{p}_{T,\text{inv}}$, 
applying the prescription in Eq.~\eqref{eq:metprescription}, but replacing $\ptmiss\to\ptmissX$, gives
\begin{equation}\label{eq:mrecalt}
    \begin{aligned}
    \big(\mrecX\big)^{2} ={}& \left(E^{(1)}_{\text{vis}}+E^{(2)}_{\text{vis}}+|\pmissX|\right)^{2} \\
        &- \left|\vec{p}^{\,(1)}_{\text{vis}}+\vec{p}^{\,(2)}_{\text{vis}}+\pmissX\right|^{2} ,
    \end{aligned}
\end{equation}
with CMS reporting that $\mrecX$ provides better separation between signal and SM background than $m_{\text{rec}}$~\cite{CMS:2024nmz}.

Both $m_{\text{rec}}$ and $\mrecX$ inherit two biases from the prescription itself. 
By discarding the neutrino momentum along the beam direction, the method can lose a large fraction of the invisible energy, particularly when the $\tau^{+}\tau^{-}$ system is produced in the forward region~\cite{Kalinowski2025Efficient, ATLASTrigMET2020}.
Moreover, the partial cancellation of the two invisible transverse momenta described in Section~\ref{sec:kinematics} reduces the energy recovered in the transverse plane. Both distributions therefore remain shifted below the true mass. 
The difference lies in the source of transverse mismeasurement: $m_{\text{rec}}$ is affected by $\etmiss$ resolution and pileup~\cite{CMSMET2019}, whereas $\mrecX$ is exact only for a mediator at rest in the transverse plane. From the momentum balance above, $\ptmissX=\vec{p}_{T,\text{inv}}-\vec{p}_{T}^{\,X}$, so when the mediator recoils against a hard initial-state jet, $\ptmissX$ departs from the true invisible momentum by the mediator transverse momentum $\vec{p}_{T}^{\,X}$~\cite{CMS2025DeepMET, CMS2017ParticleFlow}. Following Ref.~\cite{CMS:2024nmz}, in the remainder of this work we use $\mrecX$, and refer to it simply as the reco mass.

\subsection{Missing Mass Calculator (MMC)}
\label{sec:mmc}

The MMC provides an alternative to hard kinematic constraints by introducing a probabilistic treatment of the $\tau$ decay kinematics. Instead of forcing the neutrinos to be collinear with the visible decay products or discarding the longitudinal components of the invisible momenta, the MMC imposes the $\tau$ mass-shell conditions of Eq.~(\ref{eq:mass}) and resolves the remaining degrees of freedom by selecting, among all kinematically allowed configurations, the one most consistent with the measured angular distributions of the $\tau$ decays. Because no assumption is made about the relative orientation of the two visible systems, the method applies to any event topology~\cite{Elagin:2010aw}.

\subsubsection{Scan variables and phase-space restriction}\label{sec:mmc_system}

As mentioned before, the $\tau_{h}\tau_{h}$ channel has only two unknown degrees of freedom (see Table~\ref{tab:constraints}). The MMC takes them to be the azimuthal angles $(\phi_{\text{inv}}^{(1)},\,\phi_{\text{inv}}^{(2)})$, which enter only the missing momentum relations, Eqs.~\eqref{eq:metx}--\eqref{eq:mety}, and solves for the remaining four unknowns at each point on a grid in these two angles.

For the first step, as in the collinear approximation, solving the system gives:
\begin{equation}
    p_{T,\text{inv}}^{(i)} = \frac{
    \epsilon^{ij} \left( p_{T,x}^{\text{miss}} \sin\phi_{\text{inv}}^{(j)} - p_{T,y}^{\text{miss}} \cos\phi_{\text{inv}}^{(j)} \right)
    }{
    \sin(\phi_{\text{inv}}^{(2)}-\phi_{\text{inv}}^{(1)})
    },
    \label{eq:pT_solution_compact}
\end{equation}
with $j\neq i$ and $\epsilon^{12}=-\epsilon^{21}=1$. Notice that the denominator leads to a degeneracy similar to that for the collinear approximation, Eq.~\eqref{eq:collinear_det}, vanishing when the two invisible directions are parallel or antiparallel in the transverse plane. Furthermore, near the degenerate configuration we also have an amplification of any mismeasurement of $\ptmiss$ by $1/|\sin(\phi_{\text{inv}}^{(2)}-\phi_{\text{inv}}^{(1)})|$. The procedure discards grid points with unphysical $p_{T,\text{inv}}^{(i)}\le 0$. 
Given $p_{T,\text{inv}}^{(i)}$ and $\phi_{\text{inv}}^{(i)}$, Eq.~\eqref{eq:mass}  determines the  pseudorapidity $\eta_{\text{inv}}^{(i)}$. This is done by writing the visible system in terms of its transverse mass, $(m_{T,\text{vis}}^{(i)})^2 \equiv (m_{\text{vis}}^{(i)})^2 + (p_{T,\text{vis}}^{(i)})^2$, and its rapidity $y_{\text{vis}}^{(i)}$, so the condition becomes $m_{T,\text{vis}}^{(i)}\cosh\!\big(\eta_{\text{inv}}^{(i)}-y_{\text{vis}}^{(i)}\big)=A^{(i)}$, with
\begin{equation}\label{eq:mass_A}
    A^{(i)} = \frac{m_{\tau}^{2}-(m^{(i)}_{\text{vis}})^{2}}{2\,p_{T,\text{inv}}^{(i)}}
              + p_{T,\text{vis}}^{(i)}\cos\Delta\phi_{\text{vis, inv}}^{(i)} ,
\end{equation}
so that
\begin{equation}\label{eq:eta_inv}
    \eta_{\text{inv}}^{(i)} = y_{\text{vis}}^{(i)} \pm \operatorname{arcosh}\!\left(\frac{A^{(i)}}{m_{T,\text{vis}}^{(i)}}\right),
\end{equation}
with two solutions per $\tau$. 

When using Eq.~(\ref{eq:mass_A}) to reconstruct $A^{(i)}$, the result must be larger or equal to $m_{T,\text{vis}}^{(i)}$. This imposes a strong upper limit on $|\Delta\phi_{\text{vis, inv}}^{(i)}|$. In fact, assuming that the latter is small, and to first order in $m_{\text{vis}}^{(i)}/ p_{T,\text{vis}}^{(i)}$, this condition reads 
\begin{equation}
    \label{eq:cota_MMC}
    |\Delta\phi_{\text{vis, inv}}^{(i)}|
    \lesssim
    \sqrt{
        \frac{m_{\tau}^2 - (m_{\text{vis}}^{(i)})^2}
             {p_{T,\text{inv}}^{(i)}\, p_{T,\text{vis}}^{(i)}}
    }.
\end{equation}

For $p_{T,\text{vis}}^{(i)}\,p_{T,\text{inv}}^{(i)}\gtrsim(50\ {\GeV} )^2$
this bound is of order tens of milliradians, so the MMC scan is restricted to a narrow region around $\phi_{\text{inv}}^{(i)} \simeq \phi_{\text{vis}}^{(i)}$.

Within this region, $A^{(i)}$ exceeds $m_{T,\text{vis}}^{(i)}$ by a relative amount of order $(m_\tau^2-(m_{\text{vis}}^{(i)})^2)/(2\,p_{T,\text{vis}}^{(i)}\,p_{T,\text{inv}}^{(i)})\sim10^{-4}$, and Eq.~\eqref{eq:eta_inv} gives $|\eta_{\text{inv}}^{(i)}-y_{\text{vis}}^{(i)}|\sim10^{-2}$. Every valid scan point therefore lies in a neighbourhood of the collinear configuration of Section~\ref{sec:collinear}, $\phi_{\text{inv}}^{(i)}\simeq\phi_{\text{vis}}^{(i)}$ and $\eta_{\text{inv}}^{(i)}\simeq y_{\text{vis}}^{(i)}$.

\subsubsection{The angular probability density}
\label{sec:mmc_pdf}

The scan over the grid yields many kinematically allowed configurations for each event, each with a candidate $m_{\tau\tau}$ and a set of neutrino momenta. To select the most probable among them, the MMC defines a probability density for the $\tau$ decay kinematics, which can be evaluated from the reconstructed quantities at each grid point. This density is based on $\dR$, the expected angular separation between the visible and invisible decay products of a $\tau$ lepton, which is sensitive to the boost of the parent and can be modelled from simulation,
\begin{equation}\label{eq:dR}
    \dR = \sqrt{\left(\eta_{\text{vis}}-\eta_{\text{inv}}\right)^{2}
                 + \left(\phi_{\text{vis}}-\phi_{\text{inv}}\right)^{2}}~.
\end{equation}
For fixed $\tau$ transverse momentum $p_T$, we find that the $\dR$ distribution peaks at small values. Furthermore, since the decay products of a $\tau$ are collimated within an angle of order $m_{\tau}/p_{T}$, this distribution narrows as $p_{T}$ increases.

If the $\tau$ polarization is neglected, the $\dR$ distribution depends only on the momentum of the parent $\tau$ and on the decay type, and not on the process that produced the tau leptons. The templates are therefore process-independent, and distributions derived from $Z/\gamma^{*}\to\tau\tau$ can be applied unchanged to any resonance. Ref.~\cite{Elagin:2010aw} therefore builds three families of templates, for leptonic, 1-prong hadronic and 3-prong hadronic decays  \footnote{\textit{1-prong} decays refer to tau decays with a single charged hadron, typically a charged pion ($\pi^\pm$), accompanied by zero or more neutral pions ($\pi^0$) and a tau neutrino ($\nu_\tau$). Similarly, \textit{3-prong} decays refer to tau decays with three charged hadrons, typically three charged pions, accompanied by zero or more neutral pions and a tau neutrino ($\nu_\tau$).}, from simulated $Z/\gamma^{*}\to\tau\tau$ events, binned in the parent momentum $p_{\tau}$ in steps of \SI{5}{\GeV} over $10 < p_{\tau} < \SI{100}{\GeV}$. Since $\dR$ is built from differences in $\eta$ and $\phi$, which are invariant under longitudinal boosts, the natural conditioning variable is the $p_T$ of the parent $\tau$, rather than $p_{\tau}$, which is not invariant. We condition on $p_{T}$ throughout (see Section~\ref{sec:mmc_impl} for details).

For use inside the per-event scan, the templates are parametrised as in Ref.~\cite{Elagin:2010aw}: the $\dR$ distribution in each $p_\tau$ bin is fitted with the sum of a Gaussian and a Landau distribution, and the dependence of each fit parameter on the parent momentum is fitted with a smooth function. This gives a continuous density $\Prob(\dR,\,p_{T})$ for each decay type.

\subsubsection{Event likelihood and the mass estimator}\label{sec:mmc_likelihood}

The aforementioned angular probability density is used to resolve the remaining kinematic degeneracy. For each point on the $(\phi_{\text{inv}}^{(1)},\,\phi_{\text{inv}}^{(2)})$ scan grid that yields a valid solution, the four-momenta of both $\tau$ are fully determined, and consequently the angular separations $\dR^{(i)}$ between the visible and invisible components are obtained. The weight of each configuration is the product of the two single-$\tau$ densities,
\begin{equation}\label{eq:likelihood}
    w = \Prob\!\left(\dR^{(1)},p_{T}^{(1)}\right)\times\Prob\!\left(\dR^{(2)},p_{T}^{(2)}\right),
\end{equation}
where $p_{T}^{(i)}$ is the transverse momentum of the $i$-th parent $\tau$ at that grid point, and the function $\Prob$ is chosen according to the decay type of each $\tau$, 1-prong or 3-prong~\cite{Elagin:2010aw}.

The MMC constructs the mass estimator from all the valid scan points rather than from a single one. For each point that admits a solution, the corresponding value of $\mtautau$ is entered into a histogram with weight $w$. The estimator of $\mtautau$ for that event is the mode of this weighted distribution. This choice is motivated by the fact that taking the maximum of the probability-weighted mass distribution marginalized over the scan directions is less sensitive to isolated, sharply peaked solutions than selecting the configuration of maximum $w$. The same construction applies to any other kinematic quantity---the individual neutrino momenta, the $\tau$ momenta, the ditau transverse momentum---by histogramming that quantity instead.

As written, Eqs.~\eqref{eq:metx}--\eqref{eq:mety} treat the measured $\ptmiss$ as exact, so that a mismeasurement of the missing transverse momentum violates the constraints outright. In such cases, the affected event may admit no solution anywhere on the grid.\footnote{Ref.~\cite{Elagin:2010aw} mitigates this by promoting the two components of $\ptmiss$ to additional scan parameters and adding a Gaussian resolution term to the likelihood for the assumed departure from the measured value.For simplicity and computational efficiency, we keep the measured $\ptmiss$ fixed, which restricts the scan to the two azimuthal angles.}

The per-event scan makes the MMC the most computationally expensive of the methods considered, with a per-event cost $\mathcal{O}(10^{4})$ times larger than that of the closed-form methods of the previous sections.

\subsection{Machine-learning regression (DNN)}\label{sec:dnn}

The regression DNN replaces an explicit prescription for $\pinv$ with a mapping learned from simulation. Following Ref.~\cite{articlereplication}, a fully connected neural network is trained to return $m_{\tau\tau}$ directly from the reconstructed kinematics. The prescription for the invisible system is therefore implicit: the network learns, from events in which the true $m_{\tau\tau}$ is known, how the measured objects relate to the full mass of Eq.~\eqref{eq:mtautau}.

The input to the DNN is a vector of reconstructed quantities consisting of the four-momenta of the two $\tau_h$ candidates and the two components of $\vec{p}_{T}^{\,\mathrm{miss}}$. 
\begin{equation}\label{eq:dnn_input}
    \vec{x} = \left(\pvis^{(1)},\ \pvis^{(2)},\ p_{T,x}^{\text{miss}},\ p_{T,y}^{\text{miss}}\right).
\end{equation}
Here, the $\tau_h$ candidates are labeled as $(1)$ and $(2)$ according to their transverse momentum, with $(1)$ denoting the leading candidate.

The output is an estimate of $\mtautau$. The network is a sequence of layers, each of which computes $\vec{h}_{k}=f(W_{k}\,\vec{h}_{k-1}+\vec{b}_{k})$ from the previous one, with weights $W_{k}$, biases $\vec{b}_{k}$ and a nonlinear activation function $f$, starting from $\vec{h}_{0}=\vec{x}$. The weights and biases are fitted on simulated events in which the generated mass is known, by minimizing a loss function that measures the difference between the predicted and the generated mass.

Like the visible mass, the DNN is defined for every event. It makes no explicit assumption on the $\tau$ decay kinematics, such as those of the collinear approximation, and its evaluation requires a single pass through the network per event instead of the per-event scan of the MMC, making it more computationally efficient. Its output depends on the mass range and the processes of the training sample, and it is less directly interpretable than the methods described above.

Once trained, the network evaluates each event at a cost $\mathcal{O}(10)$ times larger than that of the closed-form methods, and $\mathcal{O}(10^{-3})$ times that of the MMC; the training is performed once and does not enter the per-event cost.

\section{Simulation and implementation}\label{sec:implementation}

\subsection{\texorpdfstring{\PZprime}{Z'} benchmark models}\label{sec:benchmarks}

As mentioned in the Introduction, we will compare the mass reconstruction methods on the ditau decay of a \PZprime boson. To this end, we write its interaction with the SM fermions, with one charge per chiral current,
\begin{equation}\label{eq:zp_lagrangian}
    \begin{aligned}
    -\mathcal{L}_{Z'} = g_{Z'}\,Z'_{\mu}\Big[&
        \zeta_{Qu}\,\bar u_{L}\gamma^{\mu}u_{L} + \zeta_{Qd}\,\bar d_{L}\gamma^{\mu}d_{L} \\
      &+ \zeta_{Ru}\,\bar u_{R}\gamma^{\mu}u_{R} + \zeta_{Rd}\,\bar d_{R}\gamma^{\mu}d_{R} \\
      &+ \zeta_{L\nu}\,\bar\nu_{L}\gamma^{\mu}\nu_{L} + \zeta_{Le}\,\bar e_{L}\gamma^{\mu}e_{L} \\
      &+ \zeta_{Re}\,\bar e_{R}\gamma^{\mu}e_{R}\Big],
    \end{aligned}
\end{equation}
where each $\zeta$ is a $3\times3$ hermitian matrix in generation space. Thus, in addition to the \PZprime mass, a full phenomenological description of this model requires the definition of the 42 couplings above. Given the very large parameter space, it is necessary to impose additional assumptions.

One such assumption lies on the so-called SSM ~\cite{Altarelli:1989ff}, which maps the $\zeta$ matrices to the SM couplings of the $Z$ boson, that is, $\zeta_{L}^{f}=T_{3}^{f}-Q_{f}s_{W}^{2}$ and $\zeta_{R}^{f}=-Q_{f}s_{W}^{2}$, being diagonal on flavour space. Thus, in addition to $m_{Z'}$, the only additional parameter is the overall $g_{Z'}$ coupling.

A second convenient assumption is the $B-L$ model~\cite{Marshak:1979fm}, where the associated gauge symmetry is identified as $U(1)_{B-L}$. In this case, the $\zeta$ matrices are again diagonal in flavour space, and lepton couplings are scaled by a factor $-3$ with respect to quark couplings.

Finally, we consider a \PZprime with $B-L$ charges restricted to the third generation, which we denote \BLthree. Such a \PZprime, with preferential couplings to the third generation, can arise as part of the gauge sector of UV-complete constructions, such as the 4321 model~\cite{4321} provided with a $U(2)^5$ flavour symmetry~\cite{Barbieri:2011ci}, originally proposed for a vector-leptoquark explanation of the lepton universality anomalies in $B$ decays.\footnote{Even though the hints towards non-universality have since become much weaker, the tensions within $B$ decays have not entirely vanished, see~\cite{Alguero:2023jeh}.}

{In all of these realizations, we shall assume that gauge anomalies are absent due to the inclusion of heavy particles that are too heavy to be produced at a collider.\footnote{The three benchmarks are phenomenological simplifications, defined solely by the \PZprime couplings of Eq.~\eqref{eq:zp_lagrangian}, and not UV-complete Lagrangians: each realization requires additional states, assumed heavy and not included here.} Moreover, since the three models depend on an overall coupling $g_{Z'}$, we will quote all results at $g_{Z'}=1$. The rest of our assumptions regarding couplings are summarized in Table~\ref{tab:zeta}.
\begin{table}[tb]
\centering
\footnotesize
\setlength{\tabcolsep}{3pt}
\begin{tabular}{lccc}
\toprule
 &  SSM & $B-L$ & \BLthree \\
\midrule
$\zeta_{Qu}$   &  $0.35$ & $1/3$ & $\mathrm{diag}(0,0,1/3)$ \\
$\zeta_{Qd}$   &  $-0.42$ & $1/3$ & $\mathrm{diag}(0,0,1/3)$ \\
$\zeta_{Ru}$   &  $-0.15$ & $1/3$ & $\mathrm{diag}(0,0,1/3)$ \\
$\zeta_{Rd}$   &  $0.077$ & $1/3$ & $\mathrm{diag}(0,0,1/3)$ \\
$\zeta_{L\nu}$ &  $0.50$ & $-1$ & $\mathrm{diag}(0,0,-1)$ \\
$\zeta_{Le}$   &  $-0.27$ & $-1$ & $\mathrm{diag}(0,0,-1)$ \\
$\zeta_{Re}$   &  $0.23$ & $-1$ & $\mathrm{diag}(0,0,-1)$ \\
\bottomrule
\end{tabular}
\caption{Chiral charges of Eq.~\eqref{eq:zp_lagrangian} for the three benchmark models. SSM and $B-L$ charges are the same in the three generations; the SSM values use $s_{W}^{2}=0.23$.}
\label{tab:zeta}
\end{table}

\begin{figure*}[t]
    \centering
    \begin{subfigure}{0.48\linewidth}
        \includegraphics[width=\linewidth]{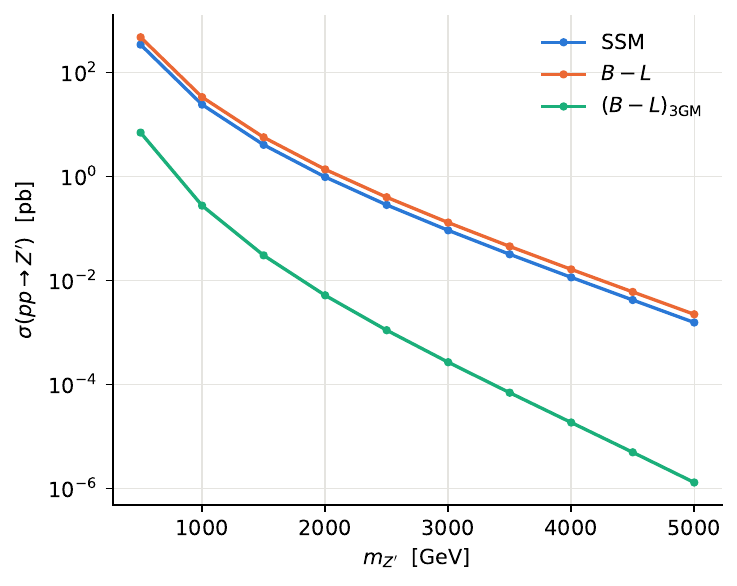}
        \caption{$\sigma(pp\to Z')$}
    \end{subfigure}
    \hfill
    \begin{subfigure}{0.48\linewidth}
        \includegraphics[width=\linewidth]{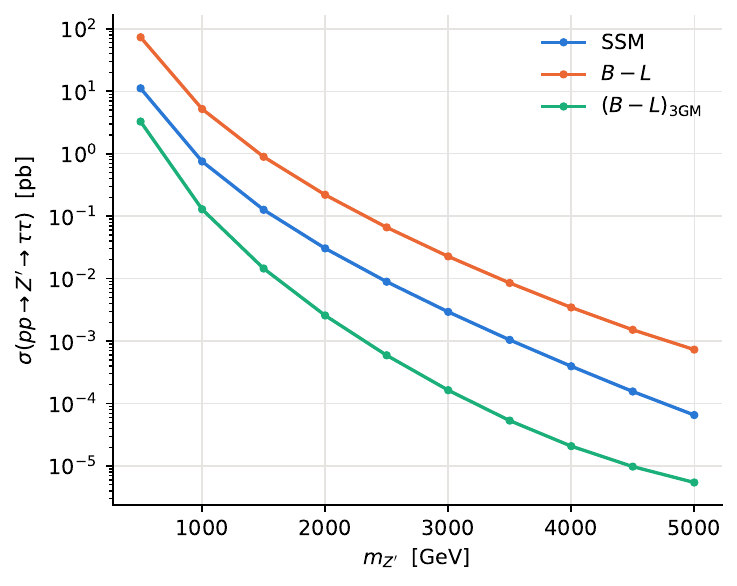}
        \caption{$\sigma(pp\to Z'\to\tau\tau)$}
    \end{subfigure}
    \caption{Production and $\tau\tau$ cross sections of the \PZprime as a function of its mass, for the three benchmark models at $g_{Z'}=1$ and $\sqrt{s}=\SI{13.6}{\TeV}$, at leading order.}
    \label{fig:zp_xs}
\end{figure*}
Figure~\ref{fig:zp_xs} shows the $pp\to Z'$ and $pp\to Z'\to\tau^+\tau^-$ production cross sections for the three models. At equal $g_{Z'}$, the \PZprime from the $B-L$ model is produced $1.41$ times more than the one from the SSM, with a $\tau\tau$ branching fraction five times larger. For the \BLthree~model, the \PZprime is produced only from $b\bar b$, which suppresses its cross section by two orders of magnitude. {Nevertheless, this model also has the largest branching ratio to $\tau\tau$.} The width of the \PZprime is \SI{5.4}{\percent} {of $m_{Z'}$} for the SSM, \SI{17}{\percent} for $B-L$ and \SI{5.7}{\percent} for the \BLthree~model at $g_{Z'}=1$.

{It is worth noting that all of our evaluated points will be in the narrow-width regime, such that the shape of the $m_{\tau\tau}$ distribution is set by the reconstruction method and not by the model. Thus, to study the mass reconstruction methods of Section~\ref{sec:methods}, it suffices to generate a single signal sample using only one of the models. In the following, this is performed using the $\BLthree$ model. With this, the total number of events for each model will differ only in the normalization
\begin{equation}\label{eq:ns}
    N_{s} = \mathcal{L}\,\sigma(pp\to Z'\to\tau\tau)\,\varepsilon ,
\end{equation}
where $\mathcal{L}$ is the integrated luminosity and $\varepsilon$ is the fraction of generated events that pass the event selection to be described below. Moreover, results for different values of $g_{Z'}$ are obtained by rescaling the cross section by $g_{Z'}^{2}$.}

\subsection{Event samples and selection}\label{sec:samples}

Events are generated at $\sqrt{s}=\SI{13.6}{\TeV}$ with \textsc{MadGraph5\_aMC@NLO} v3.7.1~\cite{Alwall:2014hca}, showered and hadronized with \textsc{Pythia} v8.316~\cite{Sjostrand:2014zea}, which also handles the $\tau$ decays through its internal \textsc{Tauola}-based routine~\cite{tauola}, and passed through \textsc{Delphes} v3.5.1~\cite{deFavereau:2013fsa} for the detector simulation. The \PZprime uses the same \textsc{FeynRules}~\cite{Christensen:2008py,Alloul:2013bka} implementation as Ref.~\cite{Florez:2023jdb}.

{In order to evaluate the method of Section~\ref{sec:methods}, we generate signal events for ten \PZprime masses, from \SI{500} {\GeV} to \SI{5}{\TeV}, with $10^{6}$ events per mass. These follow the physical benchmarks of Section~\ref{sec:benchmarks}, with the width computed from the couplings of each model.}

As background we generate the SM processes that yield two $\tau_{h}$ candidates: Drell--Yan $+$ jets, $W+$jets, $t\bar{t}$, single top in the $t$-channel and in association with a $W$, and diboson production. Each background is generated separately in slices of the partonic centre-of-mass energy $\sqrt{\hat{s}}$, each with its own cross section, so that the steeply falling spectrum is populated with comparable Monte Carlo statistics up to high masses; the slices are combined with weights proportional to their cross sections. The signal, Drell--Yan and $W+$jets samples include up to three additional partons in the matrix element, matched to the parton shower with the MLM matching scheme~\cite{Alwall:2007fs}. For computational efficiency, the remaining backgrounds are generated without additional partons, so that extra jets arise only from the parton shower.

The analysis selection then requires each $\tau_{h}$ candidate to satisfy $p_{T}>\SI{70}{\GeV}$ and $|\eta|<2.1$, and the two candidates to be separated by $\Delta R(\tau_{1},\tau_{2})>0.4$. The evaluation set is further subject to the topological requirements of Ref.~\cite{CMS:2024nmz}: $\cos\Delta\phi(\tau_{h}^{1},\tau_{h}^{2})<-0.95$, $\etmiss>\SI{30}{\GeV}$ and $\cos\Delta\phi(\tau_{\text{lead}},\ptmiss)>0.9$.

\subsection{MMC implementation}\label{sec:mmc_impl}

The $\Prob(\dR,p_{T})$ templates described in Section~\ref{sec:mmc} are conditioned on the $p_T$ of the parent $\tau$, which changes across the scan, so the density is evaluated at each grid point. We build them from $pp\to Z/\gamma^{*}\to\tau\tau$ events, generated and decayed as in Section~\ref{sec:samples}, but without detector simulation. This training sample is independent of the evaluation samples, and contains about $3.9\times10^{5}$ hadronic $\tau$ decays, generated in slices of $\sqrt{\hat{s}}$ from \SI{20} {\GeV} to \SI{3} {\TeV}. We approximate the Landau component of the fit by a Moyal distribution~\cite{moyal_1,moyal_2}, which has a closed analytic form. This depends on $p_T$ and six shape parameters $c_i$ via

\begin{equation}\label{eq:mmc_param}
    f(p_{T}) = \frac{c_{0}}{p_{T}+c_{1}p_{T}^{2}} + c_{2} + c_{3}\,p_{T} + c_{4}\,p_{T}^{2},
\end{equation}
fitted over $22 < p_{T} < \SI{2150} {\GeV}$. For lower $p_T$ we evaluate the parameters at \SI{22} {\GeV}.

Since hadronic $\tau$ decays produce one or three charged hadrons, a $\tau_{h}$ jet candidate with exactly one charged constituent is assigned to the 1-prong template, and any other charged multiplicity to the 3-prong template, attributing it to a 3-prong decay in which charged tracks were lost or added in the reconstruction.

Following Eq.~\eqref{eq:cota_MMC}, the grid in $(\phi_{\text{inv}}^{(1)},\phi_{\text{inv}}^{(2)})$ is restricted to a window around the visible directions, $\phi_{\text{inv}}^{(i)}\in\phi_{\text{vis}}^{(i)}\pm\delta$ with $\delta=\SI{0.30}{\rad}$, in steps of \SI{0.005}{\rad}, which gives $120\times120$ grid points per event. The weighted mass histogram has bins of \SI{5} {\GeV} up to \SI{10} {\TeV}.

The visible mass of our $\tau_{h}$ candidates is that of the reconstructed jet, which includes energy not associated with the $\tau$ decay and exceeds $m_{\tau}$ for most candidates. However, for $m_{\text{vis}}^{(i)}>m_{\tau}$ one finds $A^{(i)}< m_{T,\text{vis}}^{(i)}$, so the reconstructed $\eta_{\rm inv}^{(i)}$ in Eq.~\eqref{eq:eta_inv} has no real solution. We therefore relax the method such that at grid points where $A^{(i)}<m_{T,\text{vis}}^{(i)}$ we keep the real part of the solution, $\eta_{\text{inv}}^{(i)}=y_{\text{vis}}^{(i)}$, so that the invisible system inherits the rapidity of the visible one. The transverse balance, Eqs.~\eqref{eq:metx}--\eqref{eq:mety}, is still imposed exactly. Events for which no grid point yields a valid solution are not assigned a mass.

\subsection{DNN training}\label{sec:dnn_impl}

For the DNN method of Section~\ref{sec:dnn}, we generate an additional event sample for training. This includes $pp\to Z/Z'\to\tau^{+}\tau^{-}$ events, with $m_{Z'}$ from \SI{250}{\GeV} to \SI{6}{\TeV} in steps of \SI{250}{\GeV}, with the \PZprime width set to \SI{3}{\percent} of its mass and the \textsc{MadGraph} Breit--Wigner cutoff at its default value of 15. The $Z$ contribution extends the training sample to low $m_{\tau\tau}$, ensuring an accurate regression in this region.

The network has three hidden layers of 16, 32 and 16 units with rectified linear activations (ReLU), defined by $f(z)=\max(0,z)$, and a single output unit with linear activation, for a total of 1265 trainable parameters. Wider and deeper architectures were also tested, but increasing the network complexity did not improve performance. The ten inputs of Eq.~\eqref{eq:dnn_input} and the target are standardized to zero mean and unit variance over the training set, allowing the network to handle quantities with different numerical scales. The output is then transformed back to {\GeV} to recover the physical mass units.

We implement the network in \textsc{TensorFlow}/\textsc{Keras} and train it with the Adam optimizer, with a learning rate of $10^{-3}$ and batches of 128 events.\footnote{Variations of the random seed, batch size, and learning rate were performed, and the DNN output was found to be robust against these changes. The results are therefore insensitive to the specific values quoted above.}

Each mass sample is split independently into training and test sets in a 90/10 ratio, so that the split is stratified in mass. Training stops when the loss on the training set has not improved for ten epochs; the test set is monitored but does not enter this criterion. The training samples were subjected to the kinematic selection criteria, whereas the evaluation samples were subjected to both kinematic and topological selection criteria {(see Section~\ref{sec:samples})}.

{Five loss functions were compared:} mean squared error (MSE), mean absolute error (MAE), Huber, log-cosh, and mass-normalized MSE. The first four follow the standard definitions implemented in TensorFlow~\cite{Terven_2025}, while the latter is obtained by normalizing MSE to the nominal mass {$m_{Z'}$}. MSE yielded the best performance and was therefore selected for training. Cartesian and cylindrical input coordinates, which carry the same information, were also compared and give compatible results. Finally, since the DNN performance varies across different mass regions, training separate DNNs for different mass ranges was explored, with events assigned according to the leading-$\tau$ $p_T$ or the reco mass, but no improvement in performance was observed.

We find that the intrinsic width $\Gamma$ of the signal samples has an impact on the DNN performance, affecting both the peak position and the width of the reconstructed mass distribution. This occurs because each nominal mass $m_{Z'}$ leads to events over a range of true masses $m_{\tau\tau}$, such that the distributions of neighbouring nominal masses overlap. For illustration, consider a nominal mass $m_{Z'}$ of \SI{500} {\GeV}, a width $\Gamma/m_{Z'}=\SI{3}{\percent}$, and a Breit-Wigner cutoff of $15\,\Gamma$. In this case, the generated $m_{\tau\tau}$ extends over $m_{Z'}\pm15\,\Gamma$, i.e. from \SIrange{275}{725} {\GeV}. With mass points spaced by \SI{250} {\GeV}, this window overlaps with those of the neighbouring points on both sides.

A strategy for suppressing this overlap can be found in~\cite{articlereplication}, where a DNN for ditau mass reconstruction with a Breit-Wigner cutoff of $5\,\Gamma$ is used, thus removing most events away from the nominal mass. While this provides a useful benchmark for the DNN performance under controlled conditions, experimentally reconstructed resonances have a finite width, and this effect should be retained when evaluating the method. {We therefore keep the cutoff at $15\,\Gamma$,} so that the network is trained on the full line shape. Consequently, part of the degradation in resolution observed here originates in the overlap of the training mass distributions rather than in the network architecture.

\section{Results}\label{sec:results}

\subsection{Signal mass distributions}\label{sec:signal_dist}

\begin{figure*}[t]
    \centering
    \begin{subfigure}{0.48\linewidth}
        \includegraphics[width=\linewidth]{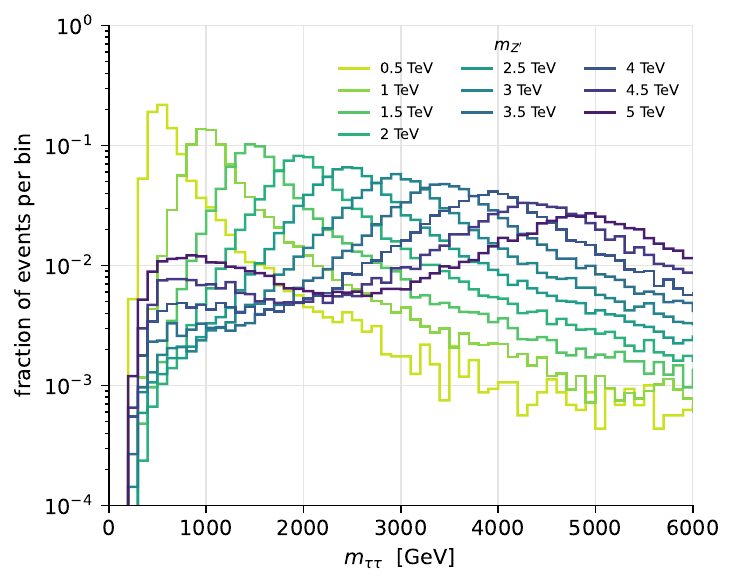}
        \caption{Collinear approximation}
    \end{subfigure}
    \hfill
    \begin{subfigure}{0.48\linewidth}
       \includegraphics[width=\linewidth]{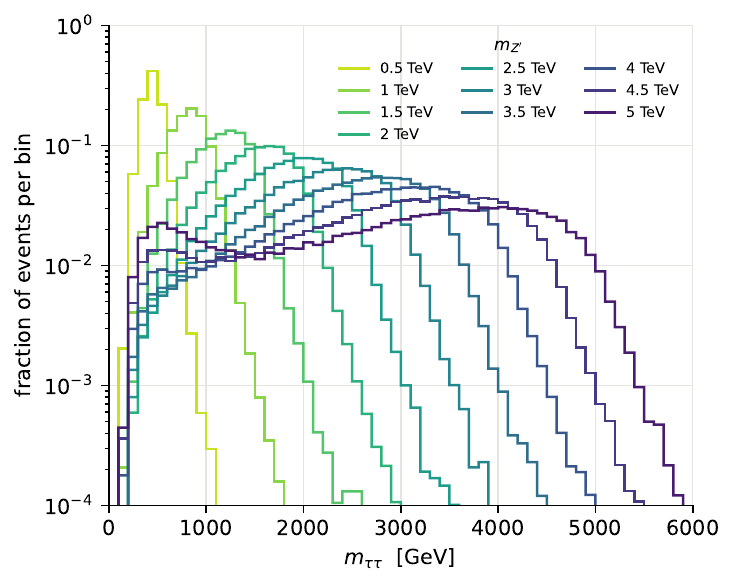}
        \caption{Reco mass}
    \end{subfigure}

    \vspace{0.3cm}

    \begin{subfigure}{0.48\linewidth}
        \includegraphics[width=\linewidth]{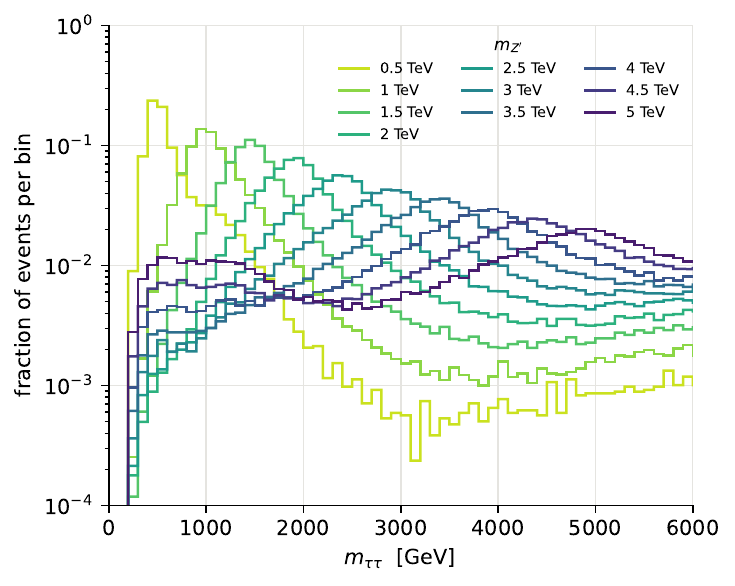}
        \caption{MMC}
     \end{subfigure}
    \hfill
    \begin{subfigure}{0.48\linewidth}
        \includegraphics[width=\linewidth]{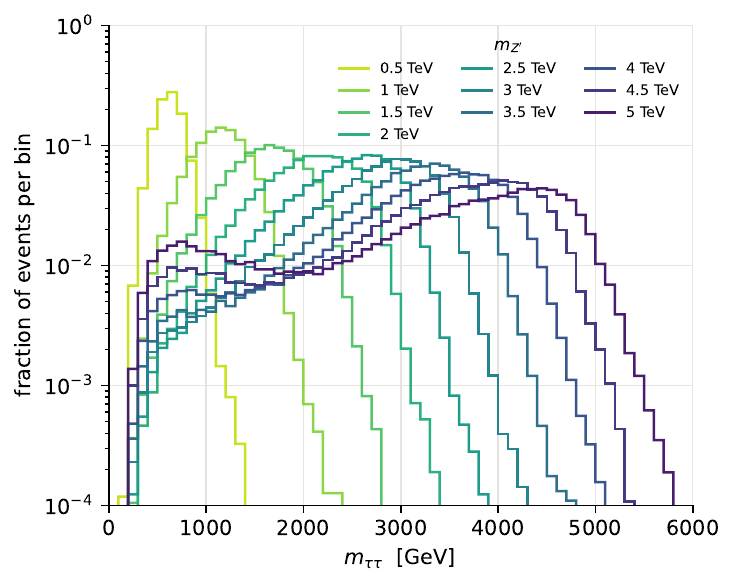}
        \caption{DNN}
    \end{subfigure}
    \caption{Reconstructed mass of the signal after the selection, for the four methods and ten \PZprime masses from \SI{0.5}{\TeV} to \SI{5}{\TeV}. Each distribution is normalized to unity.}
    \label{fig:signal_shapes}
\end{figure*}

Figure~\ref{fig:signal_shapes} shows the $m_{\tau\tau}$ distributions for the different \PZprime mass hypotheses, ranging from $0.5$ to $5.0$ {\TeV}  in steps of $0.5$ {\TeV}, for each of the four mass reconstruction methods explored in this article. The distributions are obtained after applying the event selection criteria outlined in Section~\ref{sec:samples}.
The reconstructed $m_{\tau\tau}$ follows the Breit--Wigner line shape of the resonance, peaking around the corresponding $m_{Z'}$, and widening as $m_{Z'}$ increases. Notice that this line shape is convoluted with the parton distribution functions of the protons and, since the latter fall steeply with the partonic centre-of-mass energy, they suppress the resonant peak and favour production at lower $m_{\tau\tau}$. Thus, the product develops a second peak at low masses, in addition to the resonant one, and this double-peak structure becomes more pronounced as the mass increases.\footnote{{For the DNN method, by training the network on the full line shape, this double-peak structure is always taken into account.}}

The collinear approximation and the MMC, {shown on the left column of Figure~\ref{fig:signal_shapes}}, reconstruct a full mass, so their mode lies closer to the nominal mass than that of the reco mass and the DNN methods, {which are shown on the right column}. The distributions {of the former two} have long and dispersed tails towards high masses, {the reason for this being associated to the selection keeping back-to-back $\tau_{h}$ pairs, which have a topology in which the denominators of Eqs.~\eqref{eq:collinear} and~\eqref{eq:pT_solution_compact} amplify the mismeasurement of $\ptmiss$.} For the collinear approximation, as $D\to0$ in Eq.~\eqref{eq:collinear_det} the invisible momenta of Eq.~\eqref{eq:collinear} grow without bound, so that $x_{i}\to0$ and Eq.~\eqref{eq:mcoll} shifts the event to arbitrarily high $m_{\text{coll}}$. The MMC inherits this behaviour, since its valid scan points lie in a neighbourhood of the collinear configuration (see Section~\ref{sec:mmc_system}).

In contrast, the reco mass and the DNN show a clear edge near the nominal mass, above which the distribution falls by orders of magnitude. {As explained in Section~\ref{sec:recomass}, the reco mass is expected to peak below the nominal mass, which is confirmed by our simulation. Regarding the DNN, the peak position does not follow a uniform trend across the different mass ranges: it is shifted towards higher values for low nominal masses, is approximately unbiased at intermediate masses, and shifts towards lower values for high nominal masses, due to the effect of the Breit--Wigner line shape. This behavior is consistent with the tendency of a network trained to minimize an MSE loss to produce predictions closer to the mean of the training target distribution. This effect is particularly pronounced near the boundaries of the training range, where the training data are available only on one side.

\subsection{Discovery and exclusion reach}\label{sec:reach}

\begin{table}[t]
\centering
\begin{tabular}{lc}
\toprule
Process & Events at \SI{137}{\invfb} \\
\midrule
Drell--Yan & 920 \\
$W+$jets & 158 \\
$t\bar t$ & 32.8 \\
Diboson & 26.8 \\
Single top & 5.50 \\
\bottomrule
\end{tabular}
\caption{Expected background yields in the $\tau_{h}\tau_{h}$ channel of Ref.~\cite{CMS:2024nmz}. These yields are used to normalize the simulated backgrounds in this analysis.}
\label{tab:bkg_yields}
\end{table}

We take the shape of each background from the simulation, after applying the event selection described in Section~\ref{sec:samples}, and normalize it to the corresponding yield from the CMS search with \SI{137}{\invfb}~\cite{CMS:2024nmz}, listed in Table~\ref{tab:bkg_yields}.
We assign a flat systematic uncertainty of \SI{25}{\percent} to the total background, consistent with the total background uncertainty reported in Ref.~\cite{CMS:2024nmz}. 

\begin{figure*}[t]
    \centering
    \begin{subfigure}{0.48\linewidth}
        \includegraphics[width=\linewidth]{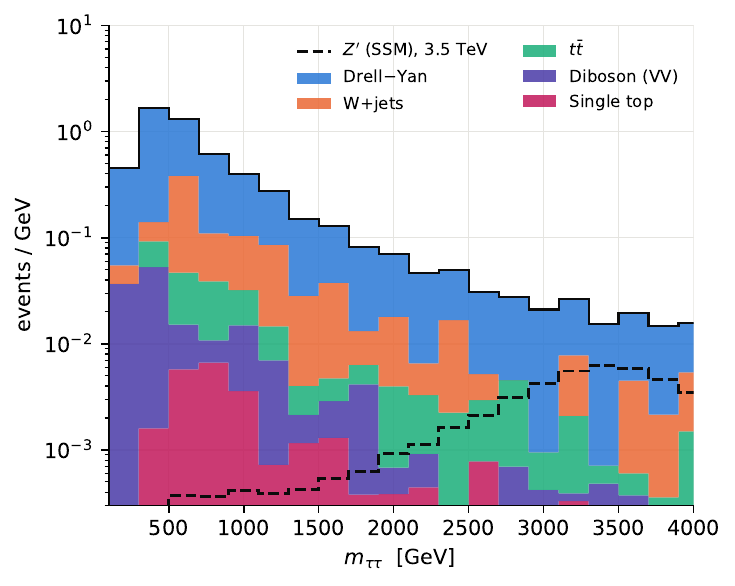}
        \caption{Collinear approximation}
    \end{subfigure}
    \hfill
    \begin{subfigure}{0.48\linewidth}
        \includegraphics[width=\linewidth]{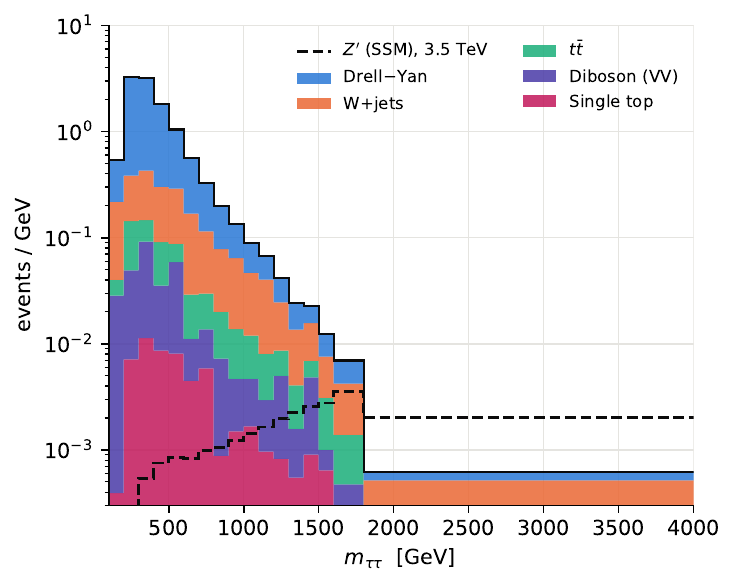}
        \caption{Reco mass}
    \end{subfigure}
    \vspace{0.3cm}
    \begin{subfigure}{0.48\linewidth}
        \includegraphics[width=\linewidth]{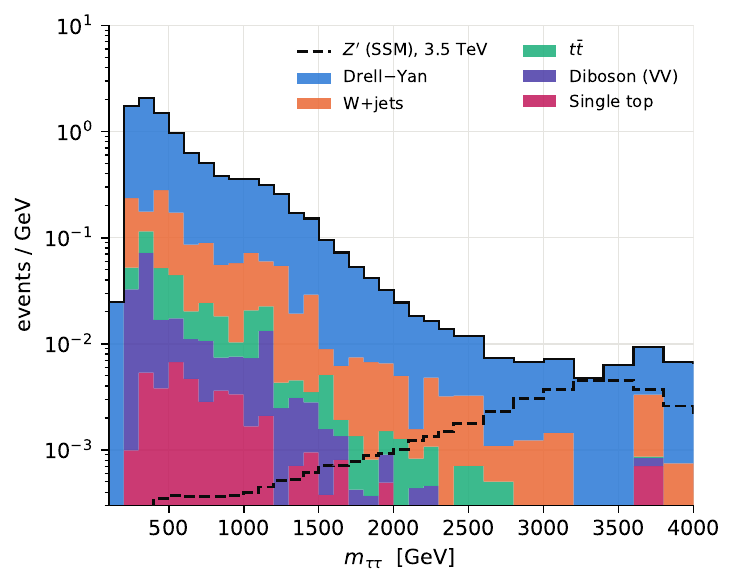}
        \caption{MMC}
    \end{subfigure}
    \hfill
    \begin{subfigure}{0.48\linewidth}
        \includegraphics[width=\linewidth]{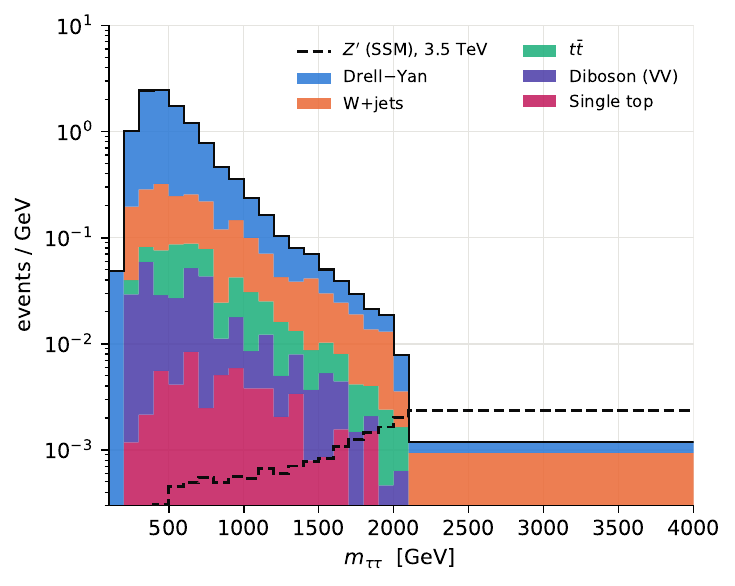}
        \caption{DNN}
    \end{subfigure}
    \caption{Simulated background after the selection, normalized to the yields of Table~\ref{tab:bkg_yields}, in the adaptive binning of each method. The dashed line shows the SSM \PZprime signal at $m_{Z'}=\SI{3.5} {\TeV}$ and $g_{Z'}=1$.}
    \label{fig:bkg_stack}
\end{figure*}
For each distribution we use an adaptive binning, starting from bins of \SI{100}{\GeV} in the range $[100, 7000]$~{\GeV}. In it, we seek to cap the statistical uncertainty of the simulated background in each bin, estimated from the Bayesian uncertainty on the selection efficiency of each process, such that it remains finite in regions with few or no simulated events. To this end, adjacent \SI{100}{\GeV} bins are merged, from low to high mass, until the merged bin satisfies two conditions: (i) the relative statistical uncertainty of the total simulated background is below its flat systematic uncertainty, requiring thus a non-zero background in each bin, and (ii) the bin is at least as wide as the previous one. Once the remaining bins can no longer satisfy these conditions, they are merged with the preceding bins into a single last overflow bin that satisfies condition (i). This ensures a statistically robust background estimate in every bin. The same criterion is applied to the four methods, so that they are compared on an equal footing.

Figure~\ref{fig:bkg_stack} shows the resulting background when using adaptive binning.
The reco mass and DNN concentrate the background at low masses, so that the simulated events above it are collected in a wide overflow bin. In contrast, the collinear approximation and the MMC extend the background to high masses, since they allow a tail, as discussed in Section~\ref{sec:signal_dist}. For all cases, the background is dominated at high $m_{\tau\tau}$ by Drell--Yan and $W+$jets. 

\begin{figure*}[t]
    \centering
    \begin{subfigure}{0.48\linewidth}
        \includegraphics[width=\linewidth]{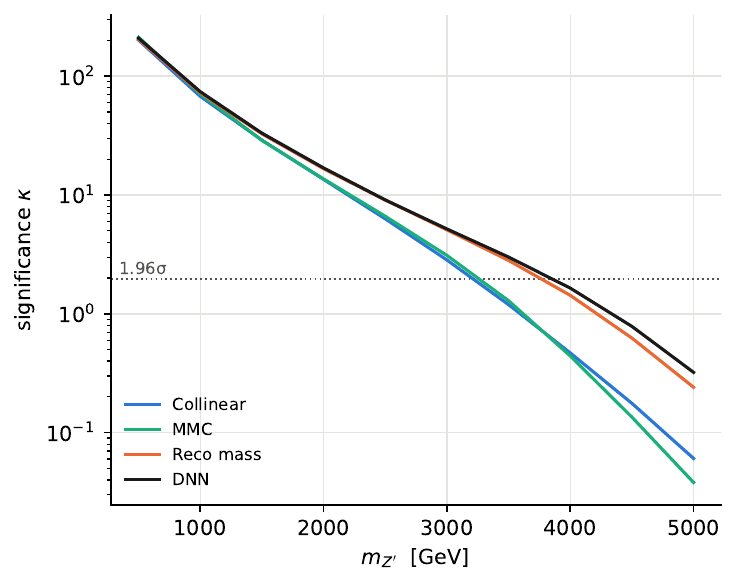}
        \caption{SSM}\label{fig:reach_ssm}
    \end{subfigure}
    \begin{subfigure}{0.48\linewidth}
        \includegraphics[width=\linewidth]{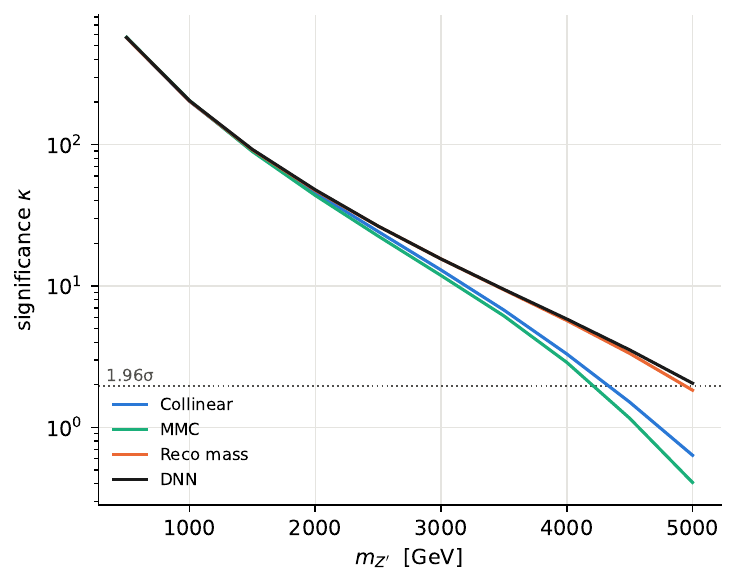}
        \caption{$B-L$}\label{fig:reach_bl}
    \end{subfigure}
    \begin{subfigure}{0.48\linewidth}
        \includegraphics[width=\linewidth]{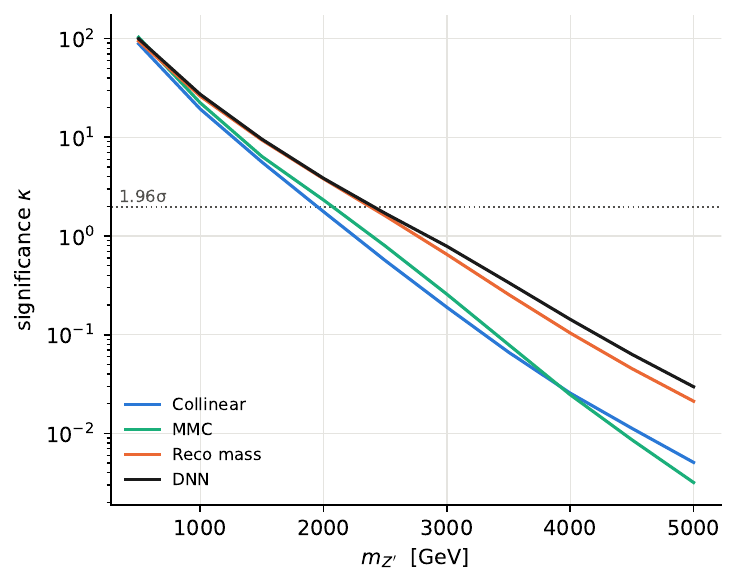}
        \caption{\BLthree}\label{fig:reach_3gm}
    \end{subfigure}
    \caption{Significance $\kappa$ as a function of $m_{Z'}$ at \SI{137}{\invfb}, $g_{Z'}=1$ and $\delta_{\text{sys}}=\SI{25}{\percent}$, for the four reconstruction methods. The dotted line marks the exclusion at \SI{95}{\percent} confidence level, $\kappa=1.96$.}
    \label{fig:reach}
\end{figure*}

The Figure also shows simulated events for an SSM \PZprime with $m_{Z'}=\SI{3.5} {\TeV}$. We see that the reco mass and the DNN collect most of the signal in the overflow bin, where it exceeds the background and dominates their significance. The two methods differ in how this is achieved: the reco mass suppresses the background more strongly, but its lower edge leaves a larger fraction of the signal below the overflow bin, mixed with the bulk of the background, whereas the DNN admits more background at high masses and keeps a larger fraction of the signal in the overflow bin. On the other hand, even though the collinear approximation and the MMC have a much larger number of signal events around the nominal mass than the other two methods, these always lie below the background for every bin. It is thus to be expected to have much better sensitivity to the model when using the reco mass and DNN methods.

In order to quantify our findings, for each method we compute the significance~\cite{Florez:2023jdb}
\begin{equation}\label{eq:kappa}
    \kappa = \frac{\sum_{i} s_{i}w_{i}}
                  {\sqrt{\sum_{i}\left[(s_{i}+b_{i}) + (\delta_{\text{sys}}b_{i})^{2}\right]w_{i}^{2}}}~,
\end{equation}
where $s_{i}$ and $b_{i}$ are the signal and background events in bin $i$, $w_{i}=\ln(1+s_{i}/b_{i})$ are the bin weights, and $\delta_{\text{sys}}=\SI{25}{\percent}$ is the background systematic uncertainty. We take $\kappa=5$ for discovery and $\kappa=1.96$ for exclusion at \SI{95}{\percent} confidence level. Since the observed data of Ref.~\cite{CMS:2024nmz} at \SI{137}{\invfb} agree with the background expectation, we can set exclusion limits for the three models.
On the other hand, by scaling the signal and the background to \SI{3000}{\invfb}, we obtain the expected reach at the HL-LHC.

\begin{figure*}[t]
    \centering
    \begin{subfigure}{0.44\linewidth}
        \includegraphics[width=\linewidth]{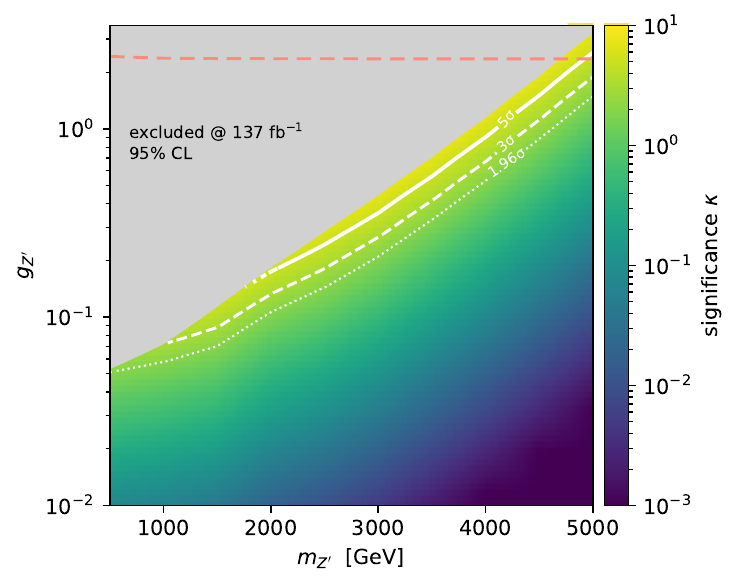}
        \caption{SSM}\label{fig:reach_ssm_HL}
    \end{subfigure}
    \begin{subfigure}{0.44\linewidth}
        \includegraphics[width=\linewidth]{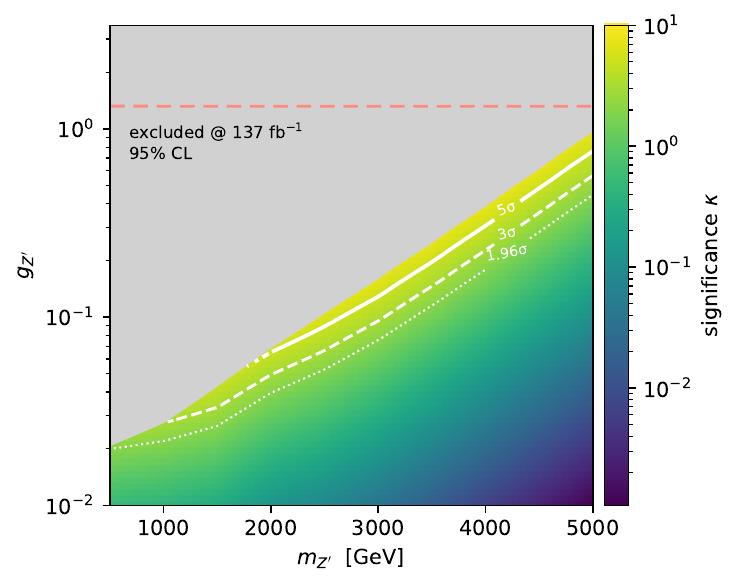}
        \caption{$B-L$}\label{fig:reach_bl_HL}
    \end{subfigure}
    \begin{subfigure}{0.44\linewidth}
        \includegraphics[width=\linewidth]{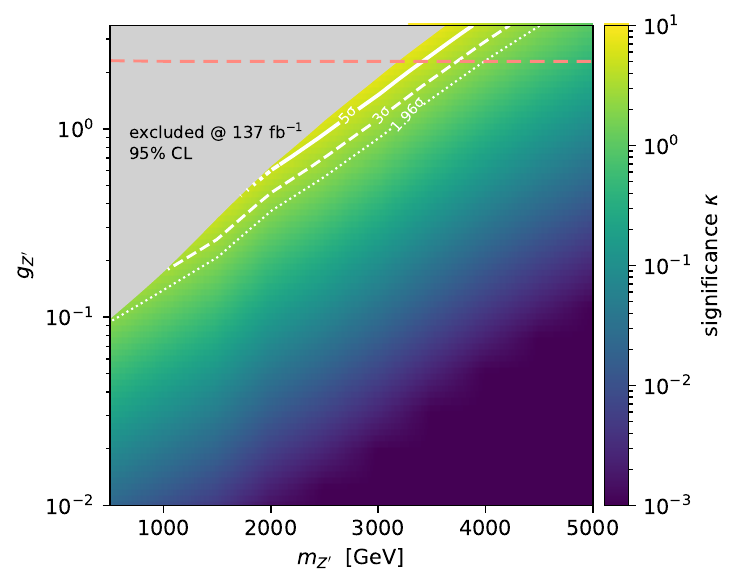}
        \caption{\BLthree}\label{fig:reach_3gm_HL}
    \end{subfigure}
    \caption{Significance $\kappa$ in the $(m_{Z'},g_{Z'})$ plane at \SI{3000}{\invfb}, with the DNN, the adaptive binning and $\delta_{\text{sys}}=\SI{25}{\percent}$. The white contours mark $\kappa=1.96$ (dotted), 3 (dashed) and 5 (solid), and the red line marks $\Gamma_{Z'}/m_{Z'}=\SI{30}{\percent}$. The grey region is excluded at \SI{95}{\percent} confidence level at \SI{137}{\invfb} ($\kappa\ge1.96$), with the same method and binning.}
    \label{fig:reach_HL}
\end{figure*}
Results for the three models outlined in Section~\ref{sec:benchmarks} are shown in Figure~\ref{fig:reach}. Here, we present $\kappa$ as a function of the \PZprime mass, comparing the four methods at \SI{137}{\invfb}, such that regions with $\kappa>1.96$ are excluded. We find that both reco mass and DNN methods have the highest exclusion potential, ruling out masses under 3.9, 5.0 and 2.4 {\TeV} with the DNN, and 3.8, 4.9 and 2.4 {\TeV} with the reco mass, for the SSM, $B-L$ and \BLthree~models, respectively. The collinear and MMC both exclude masses around 300--800 {\GeV} lower than the first two methods.

The sensitivity for the three models follows the cross sections in Figure~\ref{fig:zp_xs}. Since all the evaluated points lie in the narrow-width regime, the shape of the reconstructed mass does not depend on the model, and the reach is set mainly by $\sigma(pp\to Z'\to\tau^{+}\tau^{-})$. At equal mass, this cross section is 7--9 times larger for the $B-L$ model than for the SSM, and 15--20 times smaller for the \BLthree\ model, whose suppressed $b\bar b$ production is only partially compensated by its larger $\mathcal{B}(\tau\tau)$. Since $\sigma(pp\to Z'\to\tau^{+}\tau^{-})$ falls by about an order of magnitude per {\TeV} in this mass range, these factors translate into shifts of about \SI{1} {\TeV} in the reach with respect to the SSM. Accordingly, the cross section at the exclusion limit is similar for the three models. 

At $g_{Z'}=1$, the higher luminosity extends the exclusion of the SSM and \BLthree\ models by about 0.7--0.8~{\TeV} with respect to that at \SI{137}{\invfb}, and a discovery (exclusion) is possible for $m_{Z'}$ up to 4.1 (4.6) and 2.6 (3.1)~{\TeV} for the SSM and \BLthree\ models, respectively. For the $B-L$ model, both lie above \SI{5}{\TeV}, the highest simulated mass. Smaller couplings remain accessible over most of the mass range: a $5\sigma$ excess at \SI{3}{\TeV} requires $g_{Z'}\gtrsim0.4,\,0.1$ and $1.5$ for the SSM, $B-L$ and \BLthree\ models, respectively. At high masses, the reach is limited by the width of the resonance. Indeed, for large couplings it is possible that $\Gamma_{Z'}/m_{Z'}\gtrsim\SI{30}{\percent}$ (marked as a dashed red line on the Figure), such that the narrow-width treatment of our samples no longer applies. This implies that our procedure cannot reliably lead to a discovery for SSM masses larger than $\sim\SI{5}{\TeV}$, as well as \BLthree\ masses above $\sim\SI{4}{\TeV}$.

\subsection{Mass and coupling measurement}\label{sec:measurement}

The reach of the previous Section answers whether a \PZprime can be discovered at the HL-LHC. Here we ask how precisely its mass and coupling can be measured given a discovery, and how this precision depends on the reconstruction method. To this end, we consider a hypothetical excess from a \PZprime from the \BLthree~model at $m_{Z'}=\SI{2.5}{\TeV}$ and $g_{Z'}=g_{0}=1$ at \SI{3000}{\invfb}, where the reach of Figure~\ref{fig:reach_HL} gives a significance of about $5\sigma$. In the following we only use the reco mass and the DNN methods, as the collinear approximation and the MMC have a lower reach and a larger measurement uncertainty: the MMC gives a \SI{68}{\percent} mass range about \SI{25}{\percent} wider than that of the reco mass, while the collinear approximation is not constrained for high $m_{Z'}$ values.

The signal templates for this study come from a dedicated set of samples at $g_{Z'}=1$, varying the test \PZprime mass between $2.0$ and \SI{3.0}{\TeV}, with $10^{6}$ events per mass, generated in the narrow-width approximation. For a test mass $m$, the expected number of signal events in each bin, $S_{i}(m)$, is interpolated between the simulated masses with a cubic spline. The signal strength enters through $\mu=(g_{Z'}/g_{0})^{2}$, since the cross section scales as $g_{Z'}^{2}$.

We use the binned likelihood
\begin{equation}\label{eq:binned_like}
    -2\ln L(m,\mu,\theta) = 2\sum_{i}\left[\nu_{i}-n_{i}+n_{i}\ln\frac{n_{i}}{\nu_{i}}\right]+\theta^{2},
\end{equation}
with $\nu_{i}=\mu\,S_{i}(m)+(1+\delta_{\text{sys}}\,\theta)\,b_{i}$, with $\theta$ being the nuisance parameter of the \SI{25}{\percent} background systematic. For the data $n_{i}$ we take the expected event counts at the benchmark point with $m_{Z'}=\SI{2.5}{\TeV}$, without statistical fluctuation. The resulting uncertainties are therefore the median uncertainties expected in an experiment~\cite{Cowan:2010js}. We define
\begin{equation}\label{eq:qprofile}
    q(m,\mu) = -2\ln\frac{L(m,\mu,\hat{\hat\theta})}{L_{\max}},
\end{equation}
where $\hat{\hat\theta}$ minimizes $-2\ln L$ at fixed $(m,\mu)$ and $L_{\max}$ is the maximum over all parameters. Since $q$ follows a $\chi^{2}$ distribution with two degrees of freedom~\cite{Cowan:2010js}, the regions $q\le2.30$ and $q\le5.99$ contain the benchmark $m_{Z'}$ with \SI{68}{\percent} and \SI{95}{\percent} probability.

At \SI{68}{\percent} confidence level, the DNN constrains the mass to $[2318,\,2806]$~{\GeV} and the coupling $g_{Z'}/g_{0}$ to $[0.82,\,1.39]$, while the reco mass gives $[2288,\,2844]$~{\GeV} and $[0.77,\,1.48]$, respectively. The ranges for the reco mass are thus about \SI{14}{\percent} wider than those for the DNN in the mass, and \SI{25}{\percent} wider in the coupling. Figure~\ref{fig:contours_reco} shows the corresponding confidence regions, correlated along the two variables. The dark and light green areas indicate the \SI{68}{\percent} and \SI{95}{\percent} regions, and the cross marks the benchmark point. In all cases the regions are elongated along a diagonal band: a heavier \PZprime has a smaller production cross section, which a larger coupling compensates, so that both produce a similar number of events. 

\begin{figure*}[t]
    \centering
    \begin{subfigure}{0.48\linewidth}
        \includegraphics[width=\linewidth]{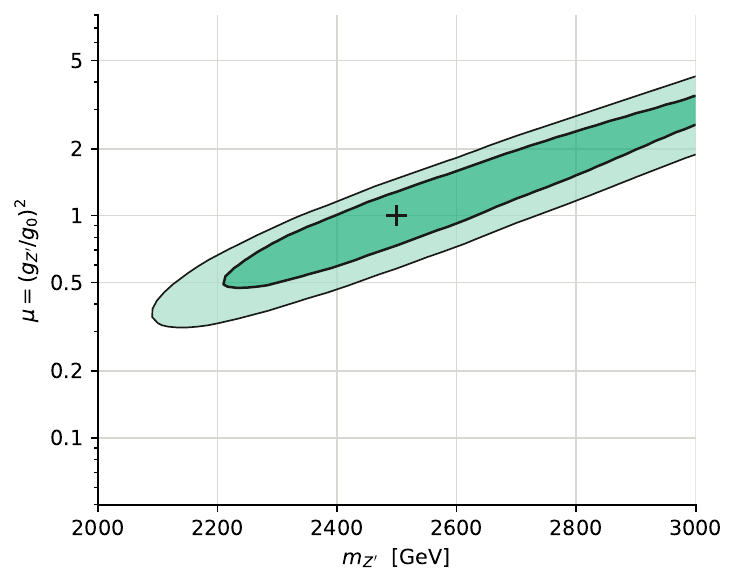}
        \caption{Reco mass}
    \end{subfigure}
    \hfill
    \begin{subfigure}{0.48\linewidth}
        \includegraphics[width=\linewidth]{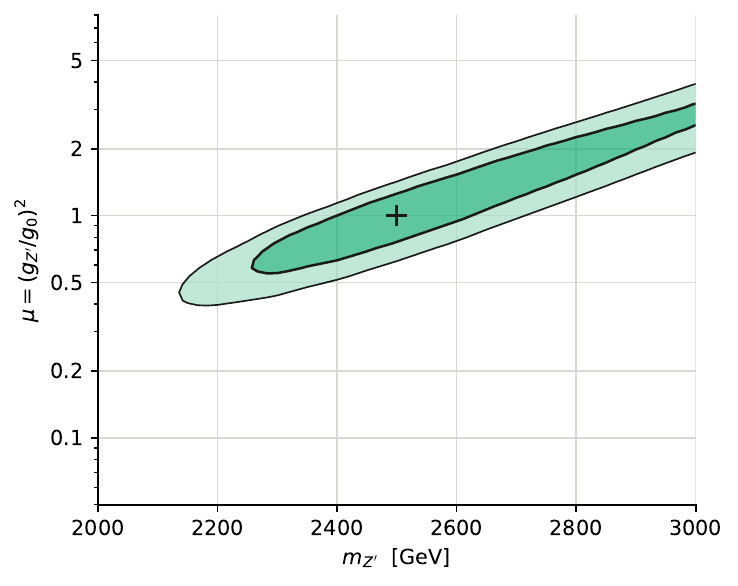}
        \caption{DNN}
    \end{subfigure}
      \caption{Confidence regions in the $(m_{Z'},\mu)$ plane obtained with the reco mass and DNN methods, using the adaptive binning strategy, given an excess for the \BLthree model at $m_{Z'}=\SI{2.5}{\TeV}$ and $g_{Z'}=1$ (cross) at \SI{3000}{\invfb}. Dark and light green regions correspond to \SI{68}{\percent} and \SI{95}{\percent} confidence level.}
    \label{fig:contours_reco}
\end{figure*}

However, the aforementioned elongation can also be traced to the adaptive binning strategy. As seen in Section~\ref{sec:reach} and Fig.~\ref{fig:bkg_stack}, the adaptive binning merges all bins above the edge of the signal into a single last overflow bin. This removes most of the shape information in the signal region. Since a \PZprime with a larger nominal mass moves its events further into the same last bin, its reconstructed mass distribution in this binning strategy changes only in normalization, which a larger coupling compensates. Thus, a heavier \PZprime with a larger coupling can leave the same excess in the overflow bin, and the regions become asymmetric, extending towards higher masses and couplings.

\section{Discussion}\label{sec:discussion}

Let us summarize our procedure and findings. To begin with, we have studied four mass reconstruction methods: the collinear approximation, the reco mass, the MMC, and the DNN regression. These have been treated as a prescription for the invisible energy and momentum found in Eq.~\eqref{eq:mgeneral}, which places each method on a common footing and makes the corresponding assumptions explicit. In the case of the reco mass, the longitudinal part of the $\pinv$ is discarded. Even though this introduces a bias, it has the advantage of being well defined for every event, depending only on measured objects. In contrast, the collinear approximation, the MMC and the DNN regressor do reconstruct a full mass, but each requires an additional input. Moreover, the collinear approximation and the MMC are not necessarily well defined for every event. In particular, the collinear approximation takes an assumption valid only in a restricted kinematic regime, the MMC uses a set of decay-kinematics templates, while the DNN by definition is reliant on an appropriate training sample.

In the \PZprime benchmarks under evaluation, the reco mass and the DNN give both the highest reach and the smallest measurement uncertainty, although the collinear approximation and the MMC place the mode of the distribution closer to the nominal mass. We thus find that the reach and the measurement depends less on the position of the mode than on the shape of the tails. In fact, the selection that suppresses the SM background keeps back-to-back $\tau_{h}$ pairs, which is the topology in which the collinear approximation and the MMC amplify the mismeasurement of $\ptmiss$, leading the background events to portray a long tail capable of burying the signal. In contrast, the edge of the reco mass and DNN keep most of the background at low reconstructed mass, such that the signal-over-background on the overflow bins becomes significant.

Regarding the reach and determination of the confidence intervals around the true $Z'$ mass, we find that the reco mass is competitive with the DNN. The two give almost the same reach up to about \SI{3} {\TeV}, and in the measurement of Fig.~\ref{fig:contours_reco} their confidence regions have almost the same orientation, with the DNN ranges about \SIrange{10}{20}{\percent} narrower. The reco mass used here, $\mrecX$ of Eq.~\eqref{eq:mrecalt}, is a closed-form function of the two $\tau_{h}$ candidates. It requires no training sample, no assumption on the $\tau$ decay kinematics and no event-by-event scan, and it does not depend on $\ptmiss$, so it is insensitive to pileup and to the $\etmiss$ resolution. On the other hand, the DNN depends on a training sample, on the mass range and processes it covers, and on the fidelity of the simulation to the detector. This means that a change in any of these requires retraining and a new validation. The reco mass can instead be validated directly on control regions in data. Therefore, in an analysis, the gain of the DNN has to be weighed against these requirements.

The potential of the HL-LHC in probing $Z'$ models by using these methods was illustrated in Fig.~\ref{fig:reach_HL}. In particular, with the DNN the HL-LHC reaches a $5\sigma$ discovery in the \BLthree~model for $Z'$ masses up to about \SI{2.6} {\TeV} at $g_{Z'}=1$, and can exclude masses up to 3.1~TeV. For an excess at \SI{2.5} {\TeV}, the ditau channel alone measures the mass within $-7\%/+12\%$ and the coupling within $-18\%/+39\%$ (see Section~\ref{sec:measurement}). Models with couplings to first and second generation fermions can naturally be better probed, with the HL-LHC achieving exclusions for $Z'$ masses well above 5~TeV.

Our study has limitations that a full analysis would address. The QCD multijet background, which the CMS search estimates from data, is not included in the simulation. Furthermore, the background systematic is a flat normalization uncertainty, without shape components, and the cross sections are computed at leading order. 

To conclude, we have compared four of the most widely used $m_{\tau\tau}$ reconstruction methods on a common footing and under realistic LHC conditions, including improvements to the implementation of the MMC and to the training of the DNN. Our main finding is that the sensitivity of high-mass searches is driven by how well a method keeps the background away from the high-mass tail, rather than by how accurately it places the signal peak. In this respect, the reco mass, a closed-form quantity built only from the two $\tau_{h}$ candidates, performs almost as well as the DNN while being considerably simpler to validate in data. We have also provided the expected discovery and exclusion reach, and the expected precision on the mass and coupling, for three $Z'$ models with the \SI{3000}{\invfb} expected at the HL-LHC. These results can serve as a guide for choosing the mass reconstruction method in future searches for heavy neutral bosons decaying to $\tau$ leptons.

\begin{acknowledgments}
The authors thank Vinaya Krishnan for kindly clarifying a methodological detail of his published work.
C.R., A.F., J.R., and A.P. gratefully acknowledge the financial support provided by the Faculty of Science at Universidad de los Andes (Bogotá, Colombia) through projects No. INV-2026-244-4227 and INV-2026-243-4164, as well as the computational resources provided by the HEP group servers. J.J.P.~acknowledges funding by the \textit{Dirección de Gestión de la Investigación} at PUCP, through grant DFI-PUCP-PI1144.
\end{acknowledgments}

\bibliographystyle{unsrt}
\bibliography{references}%

@article{articlereplication,
    author  = {Krishnan, M. B. Vinaya and Nayak, Aruna Kumar and Radhakrishnan, Asrith Krishna},
    title   = {Invariant mass reconstruction of heavy gauge bosons decaying to {$\tau$} leptons using machine learning techniques},
    journal = {European Physical Journal C},
    volume  = {84},
    pages   = {219},
    year    = {2024},
    doi     = {10.1140/epjc/s10052-024-12527-w},
    eprint  = {2304.01126},
    archivePrefix = {arXiv},
    primaryClass = {hep-ph}
}

@article{Elagin:2010aw,
  author        = {Elagin, A. and Murat, P. and Pranko, A. and Safonov, A.},
  title         = {A New Mass Reconstruction Technique for Resonances Decaying to di-tau},
  journal       = {Nucl. Instrum. Meth. A},
  volume        = {654},
  pages         = {481--489},
  year          = {2011},
  doi           = {10.1016/j.nima.2011.07.009},
  eprint        = {1012.4686},
  archivePrefix = {arXiv},
  primaryClass  = {hep-ex}
}

@article{Ellis:1987xu,
  author  = {Ellis, R. K. and Hinchliffe, I. and Soldate, M. and van der Bij, J. J.},
  title   = {{Higgs} Decay to $\tau^{+}\tau^{-}$: A Possible Signature of Intermediate Mass {Higgs} Bosons at High Energy Hadron Colliders},
  journal = {Nucl. Phys. B},
  volume  = {297},
  pages   = {221--243},
  year    = {1988},
  doi     = {10.1016/0550-3213(88)90019-3}
}

@article{4321,
  title = {Gauge leptoquark as the origin of {$B$}-physics anomalies},
  author = {Di Luzio, Luca and Greljo, Admir and Nardecchia, Marco},
  journal = {Phys. Rev. D},
  volume = {96},
  issue = {11},
  pages = {115011},
  numpages = {7},
  year = {2017},
  month = {Dec},
  publisher = {American Physical Society},
  doi = {10.1103/PhysRevD.96.115011},
  url = {https://link.aps.org/doi/10.1103/PhysRevD.96.115011}
}

@article{CMS:2024nmz,
    author = "CMS Collaboration",
    collaboration = "CMS",
    title = "{Search for heavy neutral resonances decaying to tau lepton pairs in proton-proton collisions at $\sqrt{s}=13$ TeV}",
    eprint = "2412.04357",
    archivePrefix = "arXiv",
    primaryClass = "hep-ex",
    reportNumber = "CMS-EXO-21-016, CERN-EP-2024-292",
    doi = "10.1103/PhysRevD.111.112004",
    journal = "Phys. Rev. D",
    volume = "111",
    number = "11",
    pages = "112004",
    year = "2025"
}

@article{moyal_1,
  title={The beta {Moyal}: A useful-skew distribution},
  author={Cordeiro, Gauss M and Nobre, Juv{\^e}ncio S and Pescim, Rodrigo R and Ortega, Edwin MM},
  journal={International Journal of Modern Mathematical Sciences},
  volume={10},
  number={2},
  pages={65--85},
  year={2012}
}

@techreport{moyal_2,
  title={Hand-book on statistical distributions for experimentalists},
  author={Walck, Christian},
  year={1996},
  institution={Internal Report SUF-PFY/96-01, University of Stockholm}
}

@article{pythia,
  author  = {Sj\"{o}strand, T. and Ed\'{e}n, P. and Friberg, C. and L\"{o}nnblad, L. and Miu, G. and Mrenna, S. and Norrbin, E.},
  title   = {High-energy physics event generation with {PYTHIA} 6.1},
  journal = {Comput. Phys. Commun.},
  volume  = {135},
  pages   = {238--259},
  year    = {2001},
  doi     = {10.1016/S0010-4655(00)00236-8}
}

@article{tauola,
  author  = {Decker, R. and Jadach, S. and Jezabek, M. and K\"{u}hn, J. H. and Was, Z.},
  title   = {The tau decay library {TAUOLA}: Version 2.4},
  journal = {Comput. Phys. Commun.},
  volume  = {76},
  pages   = {361--380},
  year    = {1993},
  doi     = {10.1016/0010-4655(93)90061-G}
}

@techreport{atlas_tdr,
  author        = {{ATLAS Collaboration}},
  title         = {Expected Performance of the {ATLAS} Experiment: Detector, Trigger and Physics},
  institution   = {CERN},
  number        = {CERN-OPEN-2008-020},
  year          = {2009},
  eprint        = {0901.0512},
  archivePrefix = {arXiv},
  primaryClass  = {hep-ex}
}

@article{cms_tdr,
  author  = {{CMS Collaboration}},
  title   = {{CMS} Physics Technical Design Report, {Volume II}: Physics Performance},
  journal = {J. Phys. G},
  volume  = {34},
  pages   = {995--1579},
  year    = {2007},
  doi     = {10.1088/0954-3899/34/6/S01}
}

@article{EFT-3gen,
  title = {Effective Field Theory Approach to $b\ensuremath{\rightarrow}s\ensuremath{\ell}{\ensuremath{\ell}}^{(\ensuremath{'})}$, {$B\ensuremath{\rightarrow}{K}^{(*)}\ensuremath{\nu}\overline{\ensuremath{\nu}}$} and {$B\ensuremath{\rightarrow}{D}^{(*)}\ensuremath{\tau}\ensuremath{\nu}$} with Third Generation Couplings},
  author = {Calibbi, Lorenzo and Crivellin, Andreas and Ota, Toshihiko},
  journal = {Phys. Rev. Lett.},
  volume = {115},
  issue = {18},
  pages = {181801},
  numpages = {6},
  year = {2015},
  month = {Oct},
  publisher = {American Physical Society},
  doi = {10.1103/PhysRevLett.115.181801},
  url = {https://link.aps.org/doi/10.1103/PhysRevLett.115.181801}
}

@article{nonuniversal-zprime,
  title = {{${K}^{+}\ensuremath{\rightarrow}{\ensuremath{\pi}}^{+}\ensuremath{\nu}\overline{\ensuremath{\nu}}$} and {FCNC} from nonuniversal {${Z}^{\ensuremath{'}}$} bosons},
  author = {He, Xiao-Gang and Valencia, G.},
  journal = {Phys. Rev. D},
  volume = {70},
  issue = {5},
  pages = {053003},
  numpages = {9},
  year = {2004},
  month = {Sep},
  publisher = {American Physical Society},
  doi = {10.1103/PhysRevD.70.053003},
  url = {https://link.aps.org/doi/10.1103/PhysRevD.70.053003}
}

@article{LHC-constraints_WZprime,
	title = {{LHC} constraints on {$W^{\prime}$}, {$Z^{\prime}$} that couple mainly to third generation fermions},
	volume = {80},
	issn = {1434-6052},
	url = {https://doi.org/10.1140/epjc/s10052-020-08499-2},
	doi = {10.1140/epjc/s10052-020-08499-2},
	language = {en},
	number = {10},
	urldate = {2026-10-21},
	journal = {The European Physical Journal C},
	author = {Hayreter, Alper and He, Xiao-Gang and Valencia, German},
	month = nov,
	year = {2020},
	pages = {912},
}

@article{NN2,
title = {Reconstruction of $\tau$ lepton pair invariant mass using an artificial neural network},
journal = {Nuclear Instruments and Methods in Physics Research Section A: Accelerators, Spectrometers, Detectors and Associated Equipment},
volume = {929},
pages = {29-33},
year = {2019},
issn = {0168-9002},
doi = {https://doi.org/10.1016/j.nima.2019.03.029},
url = {https://www.sciencedirect.com/science/article/pii/S0168900219303377},
author = {P. Bärtschi and C. Galloni and C. Lange and B. Kilminster}}

@article{svfit,
doi = {10.1088/1742-6596/513/2/022035},
url = {https://doi.org/10.1088/1742-6596/513/2/022035},
year = {2014},
month = {jun},
publisher = {},
volume = {513},
number = {2},
pages = {022035},
author = {Bianchini, Lorenzo and Conway, John and Friis, Evan Klose and Veelken, Christian},
title = {Reconstruction of the {Higgs} mass in {$H\to\tau\tau$} Events by Dynamical Likelihood techniques},
journal = {Journal of Physics: Conference Series}}

@article{exclusion-limits-BSM,
	title = {A case study about the mass exclusion limits for the {BSM} vector resonances with the direct couplings to the third quark generation},
	volume = {80},
	issn = {1434-6052},
	url = {https://doi.org/10.1140/epjc/s10052-020-7732-1},
	doi = {10.1140/epjc/s10052-020-7732-1},
	language = {en},
	number = {2},
	urldate = {2026-10-21},
	journal = {The European Physical Journal C},
	author = {Gintner, Mikuláš and Juráň, Josef},
	month = feb,
	year = {2020},
	pages = {161},
}

@article{3gen-leptoquarks-ATLAS,
	title = {Search for pair production of third-generation scalar leptoquarks decaying into a top quark and a $\tau$-lepton in pp collisions at $\sqrt{s}=13$ {TeV} with the {ATLAS} detector},
	volume = {2021},
	issn = {1029-8479},
	url = {https://doi.org/10.1007/JHEP06(2021)179},
	doi = {10.1007/JHEP06(2021)179},
	language = {en},
	number = {6},
	urldate = {2026-10-21},
	journal = {Journal of High Energy Physics},
	author = { ATLAS collaboration},
	month = jun,
	year = {2021},
	pages = {179},
}

@article{Kalinowski2025Efficient,
  author  = {A. Kalinowski and W. Matyszkiewicz},
  title   = {Efficient tau-pair invariant mass reconstruction with simplified matrix element techniques},
  journal = {Nuclear Instruments and Methods in Physics Research Section A: Accelerators, Spectrometers, Detectors and Associated Equipment},
  year    = {2025},
  date    = {2025-09-30},
  url     = {https://arxiv.org/pdf/2509.26069}
}

@article{Matyszkiewicz2025TauPair,
  author  = {W. Matyszkiewicz and A. Kalinowski},
  title   = {Tau-pair Invariant Mass Estimation Using Maximum Likelihood Estimation and Collinear Approximation},
  journal = {Acta Physica Polonica B Proceedings Supplement},
  year    = {2025},
  date    = {2025-06-26},
  url     = {https://inspirehep.net/files/f8b8390de2c37bc8b6d38db452b68eb5}
}

@article{ATLAS2018DitauHeavy,
    author = "Aaboud, Morad and others",
    collaboration = "ATLAS",
    title = "{Search for additional heavy neutral Higgs and gauge bosons in the ditau final state produced in 36 fb$^{-1}$ of pp collisions at $ \sqrt{s}=13 $ TeV with the ATLAS detector}",
    eprint = "1709.07242",
    archivePrefix = "arXiv",
    primaryClass = "hep-ex",
    reportNumber = "CERN-EP-2017-199",
    doi = "10.1007/JHEP01(2018)055",
    journal = "JHEP",
    volume = "01",
    pages = "055",
    year = "2018"
}

@article{Aasvold2010MassReconstruction,
  author  = {Alette Aasvold},
  title   = {A study of mass reconstruction in {$Z^\circ \to \tau^+\tau^-$}},
  year    = {2010},
  date    = {2010-05-28},
  url     = {https://ift.wiki.uib.no/images/5/53/Thesis_aasvold.pdf}
}

@article{2024-ATLAS-top-philic,
    author = "Aad, Georges and others",
    collaboration = "ATLAS",
    title = "{Search for top-philic heavy resonances in pp collisions at $\sqrt{s}=13$~$\text {TeV}$ with the ATLAS detector}",
    eprint = "2304.01678",
    archivePrefix = "arXiv",
    primaryClass = "hep-ex",
    reportNumber = "CERN-EP-2023-048",
    doi = "10.1140/epjc/s10052-023-12318-9",
    journal = "Eur. Phys. J. C",
    volume = "84",
    number = "2",
    pages = "157",
    year = "2024"
}

@article{DM-tau-cms,
	title = {Search for dark matter produced in association with a {Higgs} boson decaying to a $\tau$ lepton pair in proton-proton collisions at $\sqrt{s}=13$ {TeV}},
	volume = {2025},
	issn = {1029-8479},
	url = {https://doi.org/10.1007/JHEP10(2025)170},
	doi = {10.1007/JHEP10(2025)170},
	language = {en},
	number = {10},
	urldate = {2026-10-21},
	journal = {Journal of High Energy Physics},
	author = {CMS collaboration},
	month = oct,
	year = {2025},
	pages = {170},
}

@article{scalar-bottom-cms,
	title = {Search for a new scalar resonance decaying to a {Higgs} boson and another new scalar particle in the final state with two bottom quarks and two photons in proton-proton collisions at $\sqrt{s}=13$ {TeV}},
	volume = {2025},
	issn = {1029-8479},
	url = {https://doi.org/10.1007/JHEP12(2025)178},
	doi = {10.1007/JHEP12(2025)178},
	language = {en},
	number = {12},
	urldate = {2026-10-21},
	journal = {Journal of High Energy Physics},
	author = {CMS collaboration},
	month = dec,
	year = {2025},
	pages = {178},
}

@article{a-searches-ATLAS,
	title = {Search for a new pseudoscalar decaying into a pair of bottom and antibottom quarks in top-associated production in $\sqrt{s}=13$ {TeV} proton–proton collisions with the {ATLAS} detector},
	volume = {85},
	issn = {1434-6052},
	url = {https://doi.org/10.1140/epjc/s10052-025-14507-0},
	doi = {10.1140/epjc/s10052-025-14507-0},
	language = {en},
	number = {8},
	urldate = {2026-10-21},
	journal = {The European Physical Journal C},
	author = {ATLAS Collaboration},
	month = aug,
	year = {2025},
	pages = {886},
}

@article{Hayrapetyan2025DeepTauV25,
  author  = {A. Hayrapetyan and others},
  title   = {Identification of tau leptons using a convolutional neural network with domain adaptation},
  journal = {Journal of Instrumentation},
  year    = {2025},
  date    = {2025-11-07},
  doi     = {10.1088/1748-0221/20/12/P12032},
  url     = {https://doi.org/10.1088/1748-0221/20/12/P12032}
}

@article{CMS2022DeepTau,
  author  = {{CMS Collaboration}},
  title   = {Identification of hadronic tau lepton decays using a deep neural network},
  journal = {Journal of Instrumentation},
  year    = {2022},
  date    = {2022-01-20},
  doi     = {10.1088/1748-0221/17/07/P07023},
  url     = {https://doi.org/10.1088/1748-0221/17/07/P07023}
}

@article{DAmante2025ThirdGeneration,
  author  = {V. D'Amante},
  title   = {Searches for new physics that couple with third generation fermions},
  journal = {SciPost Physics Proceedings},
  year    = {2025},
  date    = {2025-07-23},
  url     = {https://scipost.org/SciPostPhysProc.17.015/pdf}
}

@article{Rodriguez-Sanchez:2025nsm,
    author = "Rodr{\'\i}guez-S{\'a}nchez, Antonio",
    editor = "Fischer, Christian S. and Guo, Feng-Kun and Pich, Antonio",
    title = "{Hadronic tau decays}",
    eprint = "2504.21732",
    archivePrefix = "arXiv",
    primaryClass = "hep-ph",
    doi = "10.1016/B978-0-443-26598-3.00027-4",
    volume = "2",
    pages = "695--720",
    year = "2026"
}

@article{Camagni2026TransformerCMS,
  author  = {Valentina Camagni},
  title   = {Multi-Scale Transformer Encoder for Di-Tau Invariant Mass Reconstruction at {CMS}},
  journal = {PoS(EPS-HEP2025)},
  year    = {2026},
  date    = {2026-01-27},
  url     = {https://cds.cern.ch/record/2951850}
}

@article{CMS2025DeepMET,
    collaboration = "CMS",
    title = "{DeepMET: Improving missing transverse momentum estimation with a deep neural network}",
    reportNumber = "CMS-PAS-JME-24-001",
    year = "2025"
}

@article{Hubisz2010BoostedMissingEnergy,
  author  = {J. Hubisz and Jing Shao},
  title   = {Mass measurement in boosted decay chains with missing energy},
  journal = {Physical Review D},
  year    = {2010},
  date    = {2010-09-06},
  url     = {https://arxiv.org/pdf/1009.1148}
}

@article{CMS2017ParticleFlow,
  author  = {{CMS Collaboration}},
  title   = {Particle-flow reconstruction and global event description with the {CMS} detector},
  year    = {2017},
  date    = {2017-06-15},
  url     = {https://arxiv.org/pdf/1706.04965}
}

@article{Balunas2023METReco,
  author  = {W. Balunas and D. Cavalli and T. Khoo and M. Klein and P. Loch and F. Piazza and C. Pizio and S. Resconi and D. Schaefer and Russell Smith and Sarah Williams},
  title   = {A Flexible and Efficient Approach to Missing Transverse Momentum Reconstruction},
  journal = {Computing and Software for Big Science},
  year    = {2023},
  date    = {2023-08-29},
  url     = {https://arxiv.org/pdf/2308.15290}
}

@article{Katz2010DitauJetTagging,
  author  = {A. Katz and M. Son and B. Tweedie},
  title   = {Ditau-jet tagging and boosted {Higgs} bosons from a multi-{TeV} resonance},
  journal = {Physical Review D},
  year    = {2010},
  date    = {2010-11-19},
  url     = {https://arxiv.org/pdf/1011.4523}
}

@article{Seeba2026ParticleTransformerTau,
  author  = {N. Seeba and Laurits Tani and T. Lange and J. Pata},
  title   = {{ParticleTransformer} is all you need for reconstructing hadronic tau leptons},
  year    = {2026},
  date    = {2026-06-16},
  url     = {https://arxiv.org/pdf/2606.18460}
}

@article{ATLAS2015TauReco,
  author  = {{ATLAS Collaboration}},
  title   = {Reconstruction of hadronic decay products of tau leptons with the {ATLAS} experiment},
  journal = {European Physical Journal C},
  year    = {2015},
  url     = {https://arxiv.org/pdf/1512.05955}
}

@article{ATLAS2024MET,
  author  = {{ATLAS Collaboration}},
  title   = {The performance of missing transverse momentum reconstruction and its significance with the {ATLAS} detector using 140 fb$^{-1}$ of $\sqrt{s}=13$ {TeV} pp collisions},
  journal = {European Physical Journal C},
  year    = {2024},
  url     = {https://arxiv.org/pdf/2402.05858}
}

@article{Gallinaro2026MuonColliderTau,
  author  = {M. Gallinaro and Lorenzo Valla and G. Marozzo and K. Dewyspelaere},
  title   = {Tau Lepton Reconstruction at the Muon Collider: Cross Section Measurement of the {H} $\to \tau^+\tau^-$ Process},
  journal = {Highlights in High-Energy Physics},
  year    = {2026},
  url     = {https://arxiv.org/pdf/2601.01674}
}

@article{CMSMET2019,
  author  = {S. Greene and others},
  title   = {Performance of missing transverse momentum reconstruction in proton-proton collisions at $\sqrt{s}=13$ {TeV} using the {CMS} detector},
  journal = {Journal of Instrumentation},
  year    = {2019},
  url     = {https://arxiv.org/pdf/1903.06078}
}

@article{ATLASTrigMET2020,
  author  = {{ATLAS Collaboration}},
  title   = {Performance of the missing transverse momentum triggers for the {ATLAS} detector during {Run}-2 data taking},
  journal = {Journal of High Energy Physics},
  year    = {2020},
  url     = {https://arxiv.org/pdf/2005.09554}
}

@article{Alwall:2007fs,
    author = "Alwall, Johan and others",
    title = "{Comparative study of various algorithms for the merging of parton showers and matrix elements in hadronic collisions}",
    eprint = "0706.2569",
    archivePrefix = "arXiv",
    primaryClass = "hep-ph",
    reportNumber = "SLAC-PUB-12604, CERN-PH-TH-2007-066, LU-TP-07-13, KA-TP-06-2007, DCPT-07-62, IPPP-07-31",
    doi = "10.1140/epjc/s10052-007-0490-5",
    journal = "Eur. Phys. J. C",
    volume = "53",
    pages = "473--500",
    year = "2008"
}

@article{Alwall:2014hca,
    author = "Alwall, J. and Frederix, R. and Frixione, S. and Hirschi, V. and Maltoni, F. and Mattelaer, O. and Shao, H. S. and Stelzer, T. and Torrielli, P. and Zaro, M.",
    title = "{The automated computation of tree-level and next-to-leading order differential cross sections, and their matching to parton shower simulations}",
    eprint = "1405.0301",
    archivePrefix = "arXiv",
    primaryClass = "hep-ph",
    reportNumber = "CERN-PH-TH-2014-064, CP3-14-18, LPN14-066, MCNET-14-09, ZU-TH-14-14",
    doi = "10.1007/JHEP07(2014)079",
    journal = "JHEP",
    volume = "07",
    pages = "079",
    year = "2014"
}

@article{deFavereau:2013fsa,
    author = "DELPHES 3 Collaboration",
    collaboration = "DELPHES 3",
    title = "{DELPHES 3, A modular framework for fast simulation of a generic collider experiment}",
    eprint = "1307.6346",
    archivePrefix = "arXiv",
    primaryClass = "hep-ex",
    doi = "10.1007/JHEP02(2014)057",
    journal = "JHEP",
    volume = "02",
    pages = "057",
    year = "2014"
}

@article{Sjostrand:2014zea,
    author = {Sj\"ostrand, T. and Ask, S. and Christiansen, J. R. and Corke, R. and Desai, N. and Ilten, P. and Mrenna, S. and Prestel, S. and Rasmussen, C. O. and Skands, P. Z.},
    title = "{An introduction to PYTHIA 8.2}",
    eprint = "1410.3012",
    archivePrefix = "arXiv",
    primaryClass = "hep-ph",
    reportNumber = "LU-TP-14-36, MCNET-14-22, CERN-PH-TH-2014-190, FERMILAB-PUB-14-316-CD, DESY-14-178, SLAC-PUB-16122",
    doi = "10.1016/j.cpc.2015.01.024",
    journal = "Comput. Phys. Commun.",
    volume = "191",
    pages = "159-177",
    year = "2015"
}

@article{Christensen:2008py,
    author = "Christensen, N. D. and Duhr, C.",
    title = "{FeynRules - Feynman rules made easy}",
    eprint = "0806.4194",
    archivePrefix = "arXiv",
    primaryClass = "hep-ph",
    reportNumber = "MSUHEP-080616, CP3-08-20",
    doi = "10.1016/j.cpc.2009.02.018",
    journal = "Comput. Phys. Commun.",
    volume = "180",
    pages = "1614-1641",
    year = "2009"
}

@article{Alloul:2013bka,
    author = "Alloul, A. and Christensen, N. D. and Degrande, C. and Duhr, C. and Fuks, B.",
    title = "{FeynRules  2.0 - A complete toolbox for tree-level phenomenology}",
    eprint = "1310.1921",
    archivePrefix = "arXiv",
    primaryClass = "hep-ph",
    reportNumber = "CERN-PH-TH-2013-239, MCNET-13-14, IPPP-13-71, DCPT-13-142, PITT-PACC-1308",
    doi = "10.1016/j.cpc.2014.04.012",
    journal = "Comput. Phys. Commun.",
    volume = "185",
    pages = "2250-2300",
    year = "2014"
}

@article{Florez:2023jdb,
    author = "Fl{\'o}rez, A. and Jones-P{\'e}rez, J. and Gurrola, A. and Rodriguez, C. and Pe{\~n}uela-Parra, J.",
    title = "{On the sensitivity reach of $\textrm{LQ}$ production with preferential couplings to third generation fermions at the LHC}",
    eprint = "2307.11070",
    archivePrefix = "arXiv",
    primaryClass = "hep-ph",
    doi = "10.1140/epjc/s10052-023-12177-4",
    journal = "Eur. Phys. J. C",
    volume = "83",
    number = "11",
    pages = "1023",
    year = "2023"
}

@article{Cowan:2010js,
    author = "Cowan, Glen and Cranmer, Kyle and Gross, Eilam and Vitells, Ofer",
    title = "{Asymptotic formulae for likelihood-based tests of new physics}",
    eprint = "1007.1727",
    archivePrefix = "arXiv",
    primaryClass = "physics.data-an",
    doi = "10.1140/epjc/s10052-011-1554-0",
    journal = "Eur. Phys. J. C",
    volume = "71",
    pages = "1554",
    year = "2011"
}

@article{Ferber:2023DarkHiggs,
  author  = {T. Ferber and A. Grohsjean and F. Kahlhoefer},
  title   = {Dark {Higgs} bosons at colliders},
  journal = {Progress in Particle and Nuclear Physics},
  year    = {2023},
  doi     = {10.1016/j.ppnp.2023.104097}
}

@article{Terven_2025,
   title={A comprehensive survey of loss functions and metrics in deep learning},
   volume={58},
   ISSN={1573-7462},
   url={http://dx.doi.org/10.1007/s10462-025-11198-7},
   DOI={10.1007/s10462-025-11198-7},
   number={7},
   journal={Artificial Intelligence Review},
   publisher={Springer Science and Business Media LLC},
   author={Terven, Juan and Cordova-Esparza, Diana-Margarita and Romero-González, Julio-Alejandro and Ramírez-Pedraza, Alfonso and Chávez-Urbiola, E. A.},
   year={2025},
   month=Apr }

@article{Altarelli:1989ff,
    author = "Altarelli, Guido and Mele, B. and Ruiz-Altaba, M.",
    title = "{Searching for New Heavy Vector Bosons in $p \bar{p}$ Colliders}",
    reportNumber = "CERN-TH-5323-89",
    doi = "10.1007/BF01556677",
    journal = "Z. Phys. C",
    volume = "45",
    pages = "109",
    year = "1989",
    note = "[Erratum: Z.Phys.C 47, 676 (1990)]"
}

@article{Marshak:1979fm,
    author = "Marshak, R. E. and Mohapatra, Rabindra N.",
    title = "{Quark - Lepton Symmetry and B-L as the U(1) Generator of the Electroweak Symmetry Group}",
    reportNumber = "Print-80-0096 (VIRGINIA TECH)",
    doi = "10.1016/0370-2693(80)90436-0",
    journal = "Phys. Lett. B",
    volume = "91",
    pages = "222--224",
    year = "1980"
}

@article{Alguero:2023jeh,
    author = "Alguer{\'o}, Marcel and Biswas, Aritra and Capdevila, Bernat and Descotes-Genon, S{\'e}bastien and Matias, Joaquim and Novoa-Brunet, Mart{\'\i}n",
    title = "{To (b)e or not to (b)e: no electrons at LHCb}",
    eprint = "2304.07330",
    archivePrefix = "arXiv",
    primaryClass = "hep-ph",
    reportNumber = "BARI-TH/23-747",
    doi = "10.1140/epjc/s10052-023-11824-0",
    journal = "Eur. Phys. J. C",
    volume = "83",
    number = "7",
    pages = "648",
    year = "2023"
}

@article{Barbieri:2011ci,
    author = "Barbieri, Riccardo and Isidori, Gino and Jones-Perez, Joel and Lodone, Paolo and Straub, David M.",
    title = "{$U(2)$ and Minimal Flavour Violation in Supersymmetry}",
    eprint = "1105.2296",
    archivePrefix = "arXiv",
    primaryClass = "hep-ph",
    doi = "10.1140/epjc/s10052-011-1725-z",
    journal = "Eur. Phys. J. C",
    volume = "71",
    pages = "1725",
    year = "2011"
}

\end{document}